\pdfoutput=1
\documentclass[sigconf,nonacm]{acmart}

\newcommand{\codeurl}{\url{https://github.com/decidesql/decide-sql}}
\newif\ifcodepublic
\codepublictrue
\newcommand{\opensource}{\ifcodepublic an open-source Python package\else a Python package, to be released as open source,\fi}

\usepackage{xspace}
\usepackage{tabularx}
\usepackage{listings}
\usepackage{enumitem}
\usepackage{tikz}
\usetikzlibrary{positioning,arrows.meta,fit,calc,backgrounds}

\setlist[itemize]{leftmargin=1.1em, labelsep=0.45em, topsep=2pt, itemsep=1pt, parsep=0pt, partopsep=0pt}
\makeatletter %
\newcommand\para{\def\@toclevel{4}%
  \@startsection{paragraph}{4}{\parindent}%
  {-3\p@ \@plus -1\p@ \@minus -.5\p@}%
  {-3.5\p@}%
  {\ACM@NRadjust{\@parfont\@adddotafter}}}
\makeatother

\newcommand{\db}{DecideSQL\xspace}
\newcommand{\bench}{DecideBench\xspace}
\newcommand{\sql}[1]{\texttt{#1}}
\newcommand{\takeaway}[1]{\par\smallskip\noindent\textbf{Takeaway.} \emph{#1}\par}
\DeclareRobustCommand{\co}[1]{\raisebox{-0.1ex}{\tikz[baseline=(c.base)]\node[circle,fill=orange!80!yellow,inner sep=0.6pt,font=\scriptsize\bfseries,minimum size=8.5pt](c){#1};}}
\newcommand{\gentable}[1]{\csname @@input\endcsname tables/gen/#1.tex }

\newcommand{\LocCore}{1{,}024\xspace}

\newcommand{\DuckVersion}{2.0.0\xspace}
\newcommand{\NRecorded}{1.0\xspace}
\newcommand{\NRecordedDeciders}{18\xspace}

\newcommand{\NInstances}{253\xspace}
\newcommand{\VehTexts}{5{,}968\xspace}

\newcommand{\NSetQueries}{169\xspace}
\newcommand{\ExplainExact}{253\xspace}
\newcommand{\MaxDiffSqlArrays}{10^{-12}\xspace}

\newcommand{\NAllQueries}{253\xspace}

\newcommand{\SqlMsMaxAll}{58\xspace}

\newcommand{\UdfOverheadMedian}{1.8\xspace}

\newcommand{\ArraysMsMax}{1.8\xspace}

\newcommand{\RatioDataAll}{1.33\xspace}

\newcommand{\RatioTextAll}{1.22\xspace}

\newcommand{\CountCoverage}{92\%\xspace}

\newcommand{\NEngines}{15\xspace}
\newcommand{\AskDecisions}{11{,}864\xspace}
\newcommand{\AskTexts}{5{,}932\xspace}
\newcommand{\AskUsdGPT}{5.51\xspace}
\newcommand{\AskUsdPplx}{0.02\xspace}
\newcommand{\AskAnswers}{64\xspace}
\newcommand{\AskExpErrors}{15\xspace}

\newcommand{\AskErrData}{16\xspace}
\newcommand{\AskErrText}{9\xspace}

\newcommand{\LiveDecisions}{308\xspace}
\newcommand{\LiveVehicles}{15\xspace}
\newcommand{\CalLabels}{20\xspace}
\newcommand{\CalEceBefore}{0.10\xspace}
\newcommand{\CalEceAfter}{0.02\xspace}

\newcommand{\MovRankText}{4\xspace}

\newcommand{\PlanAnswers}{300\xspace}
\newcommand{\PlanDecisions}{5{,}968\xspace}

\newcommand{\PlanBudget}{40\xspace}

\newcommand{\EngGainMin}{5.5\%\xspace}
\newcommand{\EngGainMax}{10\%\xspace}
\newcommand{\CostRatioMin}{19\xspace}
\newcommand{\CostRatioMax}{91\xspace}

\newcommand{\EscCellsAll}{26\xspace}
\newcommand{\EscGoldWorse}{17\xspace}

\newcommand{\EscPeopleMin}{80\%\xspace}
\newcommand{\EscPeopleMax}{98\%\xspace}
\newcommand{\SelMCutSixteenHundred}{52\%\xspace}
\newcommand{\DepTauMin}{0.7\xspace}
\newcommand{\DepTauMax}{1.8\xspace}

\newcommand{\TRKappaMin}{0.78\xspace}
\newcommand{\TRKappaMax}{0.94\xspace}

\newcommand{\LiveNliDecisions}{616\xspace}

\newcommand{\LiveNliRate}{20\xspace}

\begin{document}

\title[DecideSQL: Probabilistic Semantic Query Processing]{\db: Probabilistic Semantic Query Processing with Decision Models}

\settopmatter{authorsperrow=3}

\author{Oktie Hassanzadeh}
\affiliation{\institution{IBM}\country{USA}}
\email{hassanzadeh@us.ibm.com}

\author{Long Vu}
\affiliation{\institution{IBM}\country{USA}}
\email{lhvu@us.ibm.com}

\author{Dharmashankar Subramanian}
\affiliation{\institution{IBM}\country{USA}}
\email{dharmash@us.ibm.com}

\renewcommand{\shortauthors}{Hassanzadeh et al.}

\begin{abstract}
Semantic query engines let SQL filter and aggregate rows by what their
text says, by prompting a large language model (LLM) for every row they
read. Most return the rows the model accepts without a probability for
each answer, and those that bound their errors do so relative to an LLM
or to labels collected for one query, not to a reading of the text that
the user chooses. Decision models, small models
that return the probability of a yes instead of generating text, make
per-answer probabilities cheap, and probabilistic databases have long known
how to query such probabilities. We present \db, a semantic query engine
on DuckDB that treats a natural-language predicate as a probabilistic
relation whose probabilities a model supplies on demand. A decision store keys
every decision by its decider, question and text, so a stored decision is
not requested again, and \sql{Explain} counts the decisions a query needs before any
model is called. Calibration maps turn a model's scores into the
probability that a reference of the user's choice says yes, where the
reference can be the labels that came with the data or what the text
says. References are stored like deciders, so one SQL query yields both
an answer and the reference's answer. Answer probabilities are SQL aggregates that implement the
independent project of safe plans, and for the benchmark's queries a label planner follows each
answer's lineage to the decisions whose labels would most reduce its
expected error. \db is \opensource{} with
a web interface, and it served as the testbed of an experimental study
of decision models. On that study's benchmark, it answers every query
from its store in tens of milliseconds on a laptop, and \sql{Explain}
predicts exactly the decisions of every query that carries
probabilities to its answers.
\end{abstract}


\maketitle

\section{Introduction}
\label{sec:intro}

Semantic query engines such as LOTUS~\cite{patel2024lotus},
Palimpzest~\cite{liu2024palimpzest}, DocETL~\cite{shankar2025docetl}
and FlockMTL~\cite{dorbani2025flockmtl}, and the AI functions of cloud
data warehouses~\cite{bigquery_aisql,liskowski2026cortex}, let a query
ask what only a reader of the data can answer. Does this complaint
report a crash? Is this review positive? The engine evaluates such a
predicate by prompting a large language model (LLM) for each row it
reads and keeps the rows on which the model says yes. What the user
usually gets back is a set of rows with no probability attached, because the
LLM's yes is final. Where an engine bounds its errors, the bound is
relative to an LLM oracle or to labels the user supplies for that
query (Section~\ref{sec:related}). Optimizers estimate what a plan will
cost, but an engine that keeps no record of past decisions cannot say
how much of a query earlier queries have already paid for. Nor does the
user choose whose reading of the text the answer follows: the labels
that came with the data, a careful reader of the text, or the LLM's own.

\emph{Decision
models}~\cite{typesafe2026jev,baselabs2026elephant,perplexity2026decider}
are a new kind of model, trained for a single job. Given a text and a question, they return
the probability that the answer is yes; they generate no text, and they
answer several questions about one text in a single request. Evaluated
by a decision model, a semantic predicate becomes a probability, and a
query over such predicates becomes a query over uncertain data. That is
the setting probabilistic databases have studied for two
decades~\cite{suciu2011pdb}. Their possible-worlds semantics, lineage
and safe plans tell an engine how likely each answer is and which
inputs that likelihood depends on.

Three differences from that setting shape the design of an engine.
\begin{itemize}
\item \emph{The probabilistic relation is not given.} Any phrase is a
  predicate, so the relation of decisions is infinite, and each tuple a
  query touches costs a model call. An engine should count a query's
  decisions before paying for them, and store them so that a decision
  already made is not requested again.
\item \emph{The probabilities need a reference.} A model's probabilities
  mean little until they are calibrated, and calibration needs labels.
  Whose labels is a real choice. For movie reviews, the critic's own
  verdict and what the quoted snippet says are both reasonable meanings
  of ``positive'', and they disagree often enough to change which engine
  looks best~\cite{hassanzadeh2027decidebench}.
\item \emph{Decisions are not independent.} Complaints about one vehicle
  and reviews of one movie share errors, so answer probabilities
  computed as if they were independent are optimistic. An engine has to
  show how far its probabilities can be trusted, and where more evidence
  would help most.
\end{itemize}

We present \db, a semantic query engine on DuckDB~\cite{raasveldt2019duckdb}
built around these observations. Its central abstraction is the SQL
function \sql{decide(text, q)}, which returns the calibrated probability
that question \sql{q} holds for \sql{text}. We treat \sql{decide} as a
tuple-independent probabilistic relation with one tuple per item and
question, whose probabilities a model supplies lazily: the model is
asked once per distinct question and text, and items with identical
texts share its answer. The components of the system follow from that view.
\begin{itemize}
\item \textbf{A decision store materializes the relation.} Every decision
  is stored under its decider, its question and a hash of its text, so a
  decision that a query repeats, or that an earlier query or session
  made, is read from the store instead of being requested again. Before
  a query runs, \sql{Explain} evaluates it once with placeholder
  probabilities and reports the decisions it needs, how many the store
  holds, and what all of them would cost on each decider.
\item \textbf{Calibration is relative to a reference.} A Platt map per
  decider, question and source of labels turns a model's probabilities
  into probabilities of the reference saying yes. References are stored
  like deciders, so the same SQL computes an answer and its reference
  answer, and the user chooses what a predicate means.
\item \textbf{Answer probabilities are SQL.} Aggregates \sql{p\_any} and
  \sql{p\_none} implement the independent project of a safe
  plan~\cite{dalvi2004efficient} and its negation, so the probability of
  an answer is an expression in the \sql{SELECT} list, and expected
  counts, their variances, and the expected precision of an answer set
  and an estimate of its recall follow.
\item \textbf{Lineage drives what-if questions and labeling.} \db
  compiles the lineage of the benchmark's queries, which come with
  lineage queries, into arrays, which evaluate the answer under
  any decider, calibration map, reference or set of labels without
  rerunning SQL. A label planner uses them to pick the decision whose
  label would most reduce the answer's expected error.
\item \textbf{Deciders are interchangeable.} Decision models on a GPU
  server, a small model on a laptop, LLMs, cascades of a decision model
  and an LLM, and recorded decisions all answer the same call, so
  comparing them changes nothing but the decider.
\end{itemize}

\db is \opensource{} with a web interface; its engine
proper, from the \sql{decide} functions to the planner, is \LocCore
lines of Python. It ships with \NRecorded million recorded decisions by
\NRecordedDeciders deciders over three domains. It was the testbed of
our experimental study of decision models~\cite{hassanzadeh2027decidebench}.
With 200 labels per predicate, engines built on the best open decision
model made \EngGainMin to \EngGainMax fewer answer errors against the
data's own labels than engines built on the best open-weight LLM, at a
small fraction of the inference cost at list prices.
A companion paper demonstrates the interface~\cite{hassanzadeh2027decidesql}.
This report describes the system itself. Section~\ref{sec:model} casts
semantic queries as probabilistic queries and says where the two
differ. Sections~\ref{sec:arch}--\ref{sec:lineage} present the
architecture, query execution, deciders and references, and lineage.
Section~\ref{sec:ui} shows the interface, Section~\ref{sec:eval}
evaluates the engine and summarizes what the study found with it, and
Section~\ref{sec:related} relates \db to prior work.

\section{Semantic Queries as Probabilistic Queries}
\label{sec:model}

This section introduces the running example, defines decisions and
deciders, gives semantic queries a possible-worlds semantics, and
identifies where that semantics departs from classic probabilistic
databases. The departures motivate the components of
Sections~\ref{sec:exec}--\ref{sec:lineage}.

\para{Running example.}
NHTSA, the US vehicle safety regulator, publishes the complaints that
owners file about their vehicles. Each complaint has a free-text
narrative and a form whose fields state whether there was a fire, a
crash, an injury or a tow. \db ships these complaints as a database with
tables \sql{vehicle(vid, make, model, year)} and \sql{complaint(cid,
vid, narrative, \ldots)}. An analyst who wants the vehicles with a crash
complaint but no fire complaint writes the query of
Figure~\ref{fig:sql}. It asks two questions of every narrative and
returns, for each vehicle, the probability that the vehicle is an
answer.

\begin{figure}[t]
\begin{lstlisting}
SELECT v.vid, v.make, v.model, v.year,
       p_any(decide(c.narrative, 'crash'))
     * p_none(decide(c.narrative, 'fire')) AS p
FROM vehicle v JOIN complaint c USING (vid)
GROUP BY ALL
ORDER BY p DESC;
\end{lstlisting}
\Description{A SQL query that joins vehicles with their complaints, groups by vehicle, and multiplies p\_any of the crash decisions by p\_none of the fire decisions.}
\caption{Vehicles with a crash complaint but no fire complaint, with the
probability of each answer.}
\label{fig:sql}
\end{figure}

\para{Decisions and deciders.}
An \emph{event} $e = (i, q)$ asks question $q$ about item $i$, a row
with a text $x_i$ such as a complaint, for instance ``answer yes if,
according to this complaint, the vehicle was involved in a crash''. A
\emph{decider} returns a probability that the answer to $q$ about the
text $x_i$ is yes, and that probability is a \emph{decision}. Items with
identical texts share one decision, so $p_e = p_{x_i,q}$, but they
remain distinct events. A decision model reads the probability off its output
distribution; an LLM states an answer and a confidence, which the engine
turns into a probability. A \emph{reference} $R$ assigns each event a label
$y^R_e \in \{0,1\}$: the form field the complainant ticked, say, or what
a careful reader of the narrative concludes. A decider is
\emph{calibrated with respect to $R$} if, among the events it gives
probability about $\pi$, a fraction $\pi$ have $y^R_e = 1$. Calibration
is therefore a property of a decider and a reference together.

\para{Possible worlds.}
Consider the relation $D(i, q)$ of all events, each present with
probability $p_e$ independently of the others. A \emph{world} $W$
is a subset of $D$, the events that are true in it, and a query $Q$
over the base tables and $D$ returns $Q(W)$ in each world. A candidate
answer $t$ belongs to $Q(W)$ if and only if its \emph{lineage}
$\varphi_t$, a Boolean formula over events, is true in
$W$~\cite{suciu2011pdb}. In Figure~\ref{fig:sql}, a vehicle with
complaints $1, \ldots, n$ has the lineage
\[
\varphi_t \;=\; \Big(\bigvee_{i=1}^{n} \mathit{crash}_i\Big) \;\wedge\; \neg \Big(\bigvee_{j=1}^{n} \mathit{fire}_j\Big).
\]
The formula is \emph{read-once}: no event occurs in it twice, because
the join returns each complaint once per vehicle and the two
disjunctions ask different questions. Its probability is
therefore a product of independent factors,
\[
P(\varphi_t) \;=\; \Big(1 - \prod_{i}(1-p_{\mathit{crash}_i})\Big) \cdot \prod_{j}(1-p_{\mathit{fire}_j}),
\]
which is exactly what the query computes: \sql{p\_any} is the
independent project $1 - \prod(1-p)$ of a safe
plan~\cite{dalvi2004efficient}, and \sql{p\_none} is its complement.
Read as one relation $D_q$ per question, the query is hierarchical and
free of self-joins, the tractable side of the dichotomy for
tuple-independent databases~\cite{dalvi2012dichotomy}, which extends to
negation~\cite{fink2016negation}. Every query template of \bench has
read-once lineage of this kind. For other queries, such as one whose
lineage repeats an event, for example through a join that returns a
complaint twice in one group, the product is only an approximation. \db leaves
the plan to the author of the query, as SQL, and does not check that it
is safe.

\para{Expected counts and answer sets.}
Aggregates follow the same semantics. The number of true events in a
group has expectation $\sum_e p_e$ and, under independence, variance
$\sum_e p_e(1-p_e)$, and \db exposes both (\sql{p\_count}, \sql{p\_var}). A
query that returns a set returns the candidates whose probability
exceeds a threshold $\tau$. For the answer set $A_\tau = \{t : P_t >
\tau\}$, the expected number of errors against the reference answer is
\[
\textstyle \mathbb{E}\,|A_\tau \,\triangle\, G| \;=\; \sum_{t \in A_\tau} (1 - P_t) \;+\; \sum_{t \notin A_\tau} P_t ,
\]
where $P_t = P(\varphi_t)$. The expected precision of $A_\tau$ and an
estimate of its recall are
\[
\textstyle \sum_{t \in A_\tau} P_t \,/\, |A_\tau| \quad\text{and}\quad \sum_{t \in A_\tau} P_t \,/\, \sum_t P_t .
\]
The second is a ratio of expected counts, the expected number of true
answers in $A_\tau$ over the expected number among all candidates, and
not the expected recall, which is the expectation of a ratio.
At $\tau = 1/2$, the expected errors reduce to $\sum_t
\min(P_t, 1-P_t)$, the quantity the label planner of
Section~\ref{sec:lineage} reduces. These expectations are what the
interface shows next to every answer.

\begin{table}[t]
\caption{Where semantic queries over decision models depart from
classic probabilistic databases, and the component of \db that
addresses each departure.}
\label{tab:pdb}
\small
\setlength{\tabcolsep}{3pt}
\begin{tabularx}{\columnwidth}{@{}l>{\raggedright\arraybackslash}X>{\raggedright\arraybackslash}X@{}}
\toprule
& Classic probabilistic database & \db \\
\midrule
Tuples & stored with the data & any (item, question) pair; its probability made on demand by a model, once per distinct text, at a cost (decision store, \sql{Explain}) \\
Probability & part of the input & a model's score, calibrated with labels from a chosen reference (Platt maps, references) \\
Independence & assumed & assumed for evaluation; expected errors shown next to actual errors \\
Evidence & cleaning or conditioning & labels from the reference, placed by lineage (label planner) \\
Plans & safe plans or approximate inference & safe plans written as SQL aggregates \\
\bottomrule
\end{tabularx}
\end{table}

\para{Where semantic queries depart.}
Three differences from a classic probabilistic database shape the
system (Table~\ref{tab:pdb}). First, the tuples of $D$ are not stored with the data. A model makes
each one when a query first asks for it, the relation is infinite
because any phrase is a question, and each tuple costs a model call.
The engine must therefore materialize $D$ lazily, remember what it has
made, and tell the user what is missing before paying for it
(Section~\ref{sec:exec}). Decisions are keyed by content: two complaints
with the same narrative are two events that share one decision, which
makes reuse possible and is what \sql{Explain} counts.
Second, a probability is not part of the input but a claim about a
reference, so the engine must let the user choose the reference and must
score answers against it (Section~\ref{sec:deciders}). Third,
independence is an assumption the data do not grant. The decisions about
one vehicle share errors, through the same owner's writing or the same
defect, and our study estimated a random effect per answer with a
standard deviation of \DepTauMin to \DepTauMax on the logit
scale~\cite{hassanzadeh2027decidebench}. \db evaluates answers under
independence, as safe plans require, but puts the expected errors next
to the actual errors against the reference, so that a user sees how far
the probabilities can be trusted (Section~\ref{sec:eval-trust}), and it
uses lineage to send labels where the answer is least certain
(Section~\ref{sec:lineage}).

\section{Architecture}
\label{sec:arch}

\begin{figure*}[t]
\centering
\begin{tikzpicture}[
  box/.style={draw=black!55, rounded corners=2pt, align=center, font=\footnotesize, inner sep=3pt, fill=#1},
  box/.default=white, lbl/.style={font=\scriptsize, text=black!70},
  >={Stealth[length=4pt]}, every edge/.style={draw=black!65, thick}]
\node[box=blue!6, minimum width=4.1cm, minimum height=0.85cm] (ui) at (0,0) {\textbf{Web interface}\\[-1pt]{\scriptsize Ask \textperiodcentered{} Your own predicate \textperiodcentered{} Who decides? \textperiodcentered{} Label}};
\node[box=blue!6, minimum width=3.0cm, minimum height=0.85cm, right=0.35cm of ui] (py) {\textbf{Python API}\\[-1pt]{\scriptsize \sql{DecideSQL}: \sql{sql}, \sql{explain}, \sql{prefetch}}};
\node[box=blue!6, minimum width=3.0cm, minimum height=0.85cm, right=0.35cm of py] (cli) {\textbf{Command line}\\[-1pt]{\scriptsize \sql{decide-sql sql}, \sql{explain}, \sql{serve}}};
\node[box=gray!9, minimum width=11.15cm, minimum height=1.0cm, anchor=north west] (duck) at ($(ui.south west)+(0,-0.55)$) {};
\node[font=\footnotesize, anchor=north west, align=left] at ($(duck.north west)+(0.08,-0.06)$) {\textbf{DuckDB}\quad SQL over the domain's tables (attached read-only)};
\node[box, font=\scriptsize, anchor=south west] (udf) at ($(duck.south west)+(0.15,0.1)$) {\sql{decide(text, q)}, \sql{decide\_raw}: Arrow UDFs};
\node[box, font=\scriptsize, anchor=south west] (agg) at ($(udf.south east)+(0.25,0)$) {\sql{p\_any}, \sql{p\_none}, \sql{sum}, \sql{p\_var}: answer probabilities};
\node[box, minimum width=3.4cm, minimum height=1.05cm, anchor=north west] (exp) at ($(duck.south west)+(0,-0.6)$) {\textbf{Explain}\\[-1pt]{\scriptsize probe pass with placeholders:}\\[-2pt]{\scriptsize decisions needed, stored, cost}};
\node[box=yellow!12, minimum width=3.8cm, minimum height=1.05cm, right=0.28cm of exp] (store) {\textbf{Decision store}\\[-1pt]{\scriptsize (decider, question, text hash) $\rightarrow p$}\\[-2pt]{\scriptsize hash maps; Parquet shards}};
\node[box, minimum width=3.4cm, minimum height=1.05cm, right=0.28cm of store] (cal) {\textbf{Calibration maps}\\[-1pt]{\scriptsize Platt map per decider, question}\\[-2pt]{\scriptsize and source of labels}};
\node[box=green!6, minimum width=3.6cm, minimum height=4.05cm, anchor=north west] (lin) at ($(cli.north east)+(0.4,0)$) {};
\node[font=\footnotesize, anchor=north, align=center] at ($(lin.north)+(0,-0.08)$) {\textbf{Lineage and planner}};
\node[font=\scriptsize, anchor=center, align=left, text width=3.25cm] at ($(lin.center)+(0,-0.1)$) {Query lineage compiled into arrays.\\[4pt] Answers under any decider, map, reference or set of labels.\\[4pt] Label planner: the expected error reduction of every decision.};
\node[box=orange!9, minimum width=11.15cm, minimum height=0.85cm, anchor=north west] (dec) at ($(exp.south west)+(0,-0.6)$) {\textbf{Deciders}\quad {\scriptsize decision models (\sql{/v1/systemone}) \textperiodcentered{} laptop decider (\sql{decide-sql serve}) \textperiodcentered{} LLMs \textperiodcentered{} cascades \textperiodcentered{} recorded decisions}};
\node[box=green!6, minimum width=3.6cm, minimum height=0.85cm, anchor=north west] (ref) at (lin.west |- dec.north) {\textbf{References}\\[-1pt]{\scriptsize the data's labels \textperiodcentered{} the text \textperiodcentered{} an LLM}};
\draw[<->] (ui.south) -- (ui.south |- duck.north);
\draw[<->] (py.south) -- (py.south |- duck.north);
\draw[<->] (cli.south) -- (cli.south |- duck.north);
\draw[->] (udf.south -| exp.north) -- node[lbl, left] {probe} (exp.north);
\draw[<->] (store.north |- duck.south) -- node[lbl, right] {lookup by batch} (store.north);
\draw[->] (cal.north) -- node[lbl, right] {maps} (cal.north |- duck.south);
\draw[<->] (store.south) -- node[lbl, right] {misses, packed per text} (store.south |- dec.north);
\draw[->] (exp.east) -- (store.west);
\draw[->] (ref.west) -- (dec.east);
\draw[->] (ref.north) -- node[lbl, right] {labels} (ref.north |- lin.south);
\draw[<->] (lin.west |- duck.east) -- (duck.east);
\draw[->] (lin.west |- cal.east) -- (cal.east);
\end{tikzpicture}
\Description{Block diagram. Three front ends (web interface, Python API, command line) sit on DuckDB, which provides the decide functions and the answer-probability aggregates. Below DuckDB are Explain, the decision store and the calibration maps. The store sends missing decisions, packed per text, to the deciders: decision models, a laptop decider, LLMs, cascades and recorded decisions. References are stored like deciders. A lineage and planner component on the right reads the engine, the calibration maps and the references.}
\caption{Architecture of \db. A query flows from a front end into DuckDB, whose \sql{decide} calls look up their decisions in the store; only the missing ones reach a decider. References are stored like deciders, and the lineage component evaluates answers under any assignment of probabilities or labels.}
\label{fig:arch}
\end{figure*}
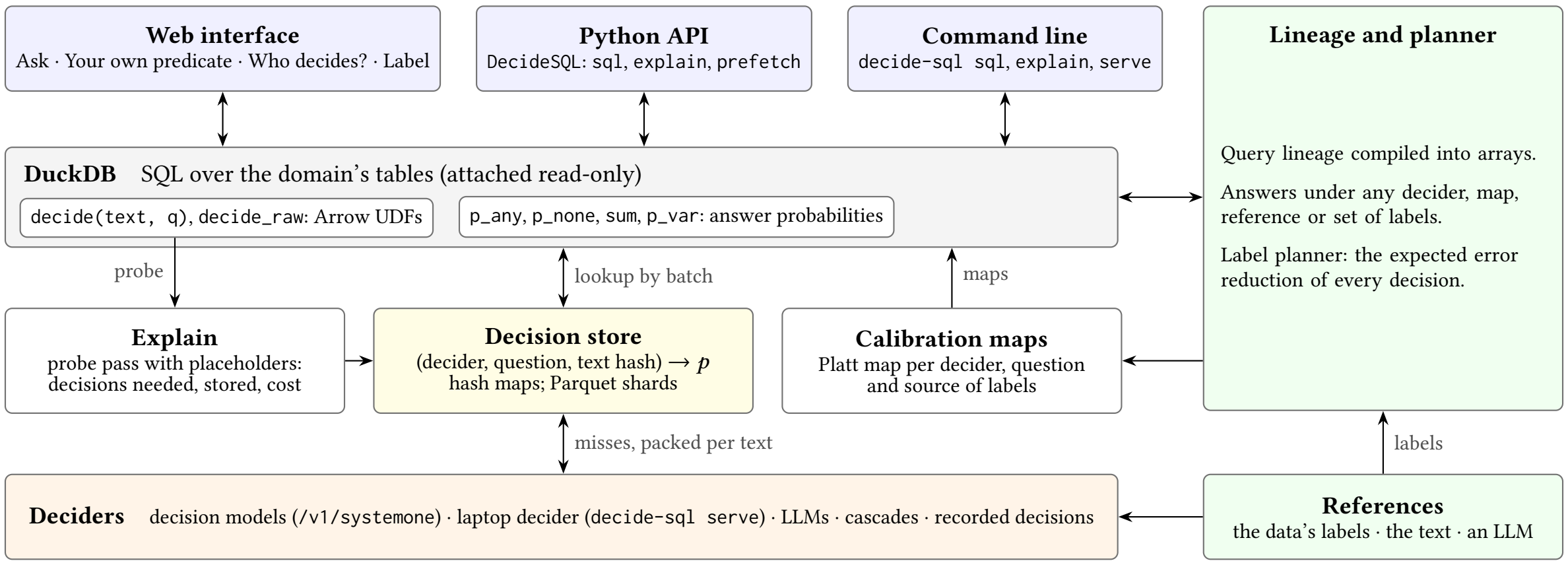

\db is a layer on DuckDB rather than a new engine (Figure~\ref{fig:arch}).
DuckDB parses, optimizes and executes every query; \db contributes the
two \sql{decide} functions, the answer-probability aggregates, and the
services behind them. A query reaches DuckDB from the web interface,
the Python API or the command line. When DuckDB evaluates a
\sql{decide} call, it hands \db a batch of rows. \db looks the batch up
in the decision store, applies the calibration map of the current
decider, question and source of labels, and returns the probabilities;
only decisions the store does not hold reach a decider, and only if the
decider has a live endpoint. \sql{Explain} runs the same query in a
probe mode that records the decisions it would read instead of reading
them. References are stores that hold labels instead of decisions, so
the same query, run over a reference, returns the reference answer.
Finally, the lineage component compiles the lineage of a benchmark
query, given as lineage queries, into arrays, which re-evaluate its answers under new probabilities or labels
far faster than rerunning the SQL. The label planner needs exactly
that, since it re-evaluates an answer for every candidate label, and our
study used the same arrays to score every engine on every query.

DuckDB does the joins, grouping, filters and aggregates, and \db stays
out of them. The only work \db adds to a query is hashing the text of
each row that asks for a decision and looking the hash up, which
Section~\ref{sec:eval-latency} measures. Everything that depends on the
semantics of decisions, from the cost of a query to the meaning of a
probability, lives in components that DuckDB never sees.

\section{Query Execution}
\label{sec:exec}

This section follows a query through the engine: the \sql{decide}
functions and their evaluation, the decision store, \sql{Explain}, live
decisions, and the aggregates that turn decisions into answer
probabilities.

\para{Decide functions.}
\sql{decide(text, q)} returns the calibrated probability that the answer
to question \sql{q} about \sql{text} is yes, and \sql{decide\_raw}
returns the decider's own probability. A question is either the name of
one of a domain's predicates, such as \sql{'crash'} or
\sql{'positive'}, which maps to the exact question the benchmark asks,
or any phrase, such as \sql{'the driver lost power steering'}, which
the engine rewrites into the benchmark's form: ``Answer yes if,
according to this text, the driver lost power steering, and no
otherwise.'' A decision that the decider refuses, or that is neither
stored nor decidable live, is \sql{NULL}, never a no, and the answer
aggregates return \sql{NULL} for a group with a missing decision, so an
answer that rests on one is unknown rather than silently negative. The
engine reports how many decisions a query was missing. (Our study, which
compared engines on complete answer sets, counted a provider's refusal
as a no instead~\cite{hassanzadeh2027decidebench}.)

\para{Vectorized evaluation.}
Both functions are DuckDB scalar functions over Arrow
arrays. DuckDB passes a batch of rows as two string arrays, texts and
questions; \db groups the batch by question, hashes each text, and
resolves the batch against the store in one pass, then returns a double
array in row order with \sql{NULL} where no decision exists. A batch is
the natural
unit for a model as well: when a batch has misses and the decider is
live, \db sends the distinct missing texts of the batch to the decider
in one call, under the engine's lock, so that DuckDB threads that reach
the same misses do not request them twice.

\para{The decision store.}
The store holds, for each decider, a map from the hash of a question to
a map from the hash of a text to a probability. Hashes are prefixes of
SHA-1 digests, so a decision is identified by its decider, what was asked and what
was read, not by the row that held the text. This makes reuse
automatic at three levels. Within a query, rows with identical text are
one decision: the \VehTexts complaints of the running example hold
\AskTexts distinct narratives, so its two questions need \AskDecisions
decisions rather than twice the number of complaints. Across queries,
any query that asks a question about a text already decided reads the
stored probability. Across sessions, the store persists: new decisions
are appended to an in-memory buffer and flushed as a new Parquet shard
per decider, under a name no other writer uses, and a store rebuilds its maps from the shards when it
starts. Processes that share a store do not lose decisions, but they do
not coordinate their requests either. The key does not record a model's
revision, prompt or packing, so a changed configuration needs a decider
name of its own. Recorded decisions of the bundle enter the same maps when a
domain is first opened, so that a recorded decider and a live one differ
only in whether misses can be filled. One store per decider is shared
by every engine in a process, which lets the interface open an engine
per decider, per calibration setting and per reference without copying
decisions.

\para{Explain.}
\sql{Explain} answers two questions before a query runs: how many
decisions it needs, and what they would cost. It runs the
query once in probe mode, in which the \sql{decide} functions record
each (question, text hash) pair they are asked for and return the
placeholder 0.5, uncalibrated, without consulting a decider. It then compares the
recorded pairs with the store, per question, and prices all of the
decisions on each decider, as if none were stored, from that decider's tokens per decision in
the domain and its list price. For the running example, \sql{Explain}
reports \AskDecisions decisions, all stored, so the query is free; from
scratch it would cost \$\AskUsdPplx on pplx-decider and \$\AskUsdGPT on
GPT-4.1. The probe is exact whenever the rows that reach each
\sql{decide} call do not depend on other decisions, which holds for
every query that carries probabilities to its answers, such as
Figure~\ref{fig:sql}: such a query reads every decision of every
candidate. A query that filters rows on one decision before asking
another is different, because the placeholder then decides which rows
the second call sees. A filter \sql{decide(x,'crash') >= 0.5} lets every
row through and a strict \sql{> 0.5} lets none through, so in general
the count is neither an upper nor a lower bound; the same holds for
\sql{CASE}, joins and \sql{LIMIT} on a decision. \sql{Explain} runs a
query; it does not analyze its SQL. For a cascade, it counts the first
decider's decisions, since how many reach the LLM depends on the
probabilities. The probe costs about as much as running the query over
the store, since it executes the same plan
(Section~\ref{sec:eval-explain}).

\para{Live decisions and packing.}
A query whose decisions are missing could fetch them batch by batch as
DuckDB asks for them, but the misses of one text would then arrive in
different batches, one question at a time. \db instead offers a
prefetch: it runs the probe, groups the missing decisions by text, and
sends one request per text that carries all of its missing questions.
Decision models answer several questions about a text in one request,
reading the text once, so packing saves both requests and computation;
it can also change the answers of models that read a request's questions
together, which our study measured to be small on the benchmark's
questions~\cite{hassanzadeh2027decidebench}. Requests go to the decider
in batches of a configurable size with bounded concurrency; a failed
batch is split in half and retried, down to single requests, so one bad
text does not lose a batch, and transient errors are retried with
exponential backoff. The interface runs the prefetch as a background job
and shows its progress, and running the query afterwards reads every
decision from the store.

\para{Answer probabilities.}
The aggregates of Section~\ref{sec:model} are DuckDB macros:
\sql{p\_any(p)} is \sql{1 - product(1 - p)}, \sql{p\_none(p)} is
\sql{product(1 - p)}, \sql{p\_count(p)} is \sql{sum(p)}, the expected
count, and \sql{p\_var(p)} is \sql{sum(p * (1 - p))}; each is
\sql{NULL} for a group with a missing decision. Each row of a group is
one event, so a join that repeats an item within a group has to be
undone before the aggregate. Because they are ordinary
aggregates, an answer probability can combine them freely with
\sql{CASE}, joins and filters on the base tables, and DuckDB parallelizes
and optimizes them like any other aggregate. A conjunction of two
questions about the same text, such as a brake complaint that was
reported to the police, is written as the product of two \sql{decide}
calls inside \sql{p\_any}; it treats the two decisions as independent,
which decisions about one text need not be. Counting conditions such as ``at least $k$ crash complaints''
need the tail of a Poisson-binomial distribution, which the lineage
component computes by dynamic programming in $O(nk)$ time for a group
of $n$ decisions.

\section{Deciders, Calibration and References}
\label{sec:deciders}

A probability in \db has three ingredients: the decider that produced
it, the calibration map that adjusted it, and the reference that the
map was fit to. This section describes each.

\para{Deciders.}
A decider is a name, a store and optionally a live backend, configured
in TOML files that map decider names to endpoints. Live deciders come in
four kinds. \emph{Decision models} sit behind the \sql{/v1/systemone} API that
decision-model servers share: a request carries one text and a set of
named questions, and the response carries the probability of a yes for
each. A batch endpoint takes many requests at once. \db ships wrappers
for the reference runtimes of pplx-decider~\cite{perplexity2026decider},
pplx-decider-flash~\cite{perplexity2026deciderflash} and
elephant-1~\cite{baselabs2026elephant}, which need a CUDA machine.
\emph{The laptop decider} runs anywhere: \sql{decide-sql serve} wraps a
zero-shot NLI cross-encoder behind the same API, rewrites each question
into a statement, and returns the probability of entailment against
contradiction. It is not a decision model, but it is the study's
zero-shot baseline and reproduces that baseline's recorded decisions
exactly, so a user without a GPU can decide predicates of their own and
check the result against the recorded runs. \emph{LLMs} sit behind any
OpenAI-compatible endpoint. The engine asks for a final yes or no and a
confidence from 50 to 100, and turns a yes with confidence $c$ into
$c/100$ and a no into $1 - c/100$. \emph{Cascades} are named
\sql{cascade:dm>llm@lo-hi}: they keep the decision model's calibrated
probability outside the band $[\mathit{lo}, \mathit{hi}]$ and take the
LLM's decision inside it, which is how published cascades spend an LLM
on uncertain decisions~\cite{patel2024lotus,wang2026jevdb}. Any decider
can also run from its \emph{recorded decisions} alone, which replay
exactly and return \sql{NULL} on a miss. Because every decider returns
a probability per event, the rest of a query never changes when the
decider does.

\para{Calibration.}
\db calibrates with Platt scaling~\cite{platt1999probabilistic}, which
fits $\hat p = \sigma(a \cdot \mathrm{logit}(p) + b)$ on labeled events
and suits small label sets better than isotonic
regression~\cite{niculescu2005predicting}. A map is kept per decider,
question and source of labels, and \sql{decide} applies the map of the
engine's current setting, while \sql{decide\_raw} bypasses it. Labels
are drawn in strata: the decider's probabilities are split into five
quantile strata of equal size, the same number of labels is drawn from
each, and each label carries the inverse of its inclusion probability as
a weight. Without strata, a rare predicate such as \emph{fire} would
receive few or no positive labels, and the map would distort the
probabilities it is meant to correct. The fit minimizes the weighted log
loss with an $L_2$ penalty on the slope, by Newton's method with a
backtracking line search, and matches the logistic regression the study
used. The default map is fit on 200 labels per predicate, the budget
that calibrated every decision model on the study's
predicates~\cite{hassanzadeh2027decidebench}. In the interface, users
can also label 20 texts of their own and see the map, its reliability
diagram and the answers of a query change at once, with no model call.

\para{References.}
A reference is a set of labels against which the engine calibrates and
scores. \db ships three kinds. \emph{The data's own labels} are fields
that the people who produced the data entered: the complaint form, the
critic's fresh or rotten verdict, the reviewer's stars. \emph{The text
reference} records what each text says, as read by a blind panel of
LLM annotators from three vendors: two readers label every question, a
third model adjudicates their disagreements, and none of them sees the
data's labels or any decider's answer (Cohen's $\kappa$ between the
readers, \TRKappaMin to \TRKappaMax per predicate). Variants of the
text reference leave out one vendor's reader, or count ambiguous texts
as yes. Finally, \emph{an LLM's own answers} can serve as a reference,
which is how a benchmark labeled by an LLM scores engines. Each
reference is loaded into a store under its own decider name, with 1 for
yes and 0 for no. The reference answer of any query is then the same
SQL, run by an engine whose decider is the reference: \sql{p\_any} over
labels is 1 exactly when some label is 1, and \sql{p\_none} is 1 exactly
when none is. The engine never needs a second implementation of a query
to score it.

This design makes the meaning of a probability explicit. A probability
calibrated on the complaint form is the probability that the form says
yes, and one calibrated on the text reference is the probability that a
reader of the narrative would. The two can differ for good reasons:
complaints often say the vehicle was towed while the form says it was
not, and the form sometimes records an injury that the narrative never
mentions. \db shows both, lets the user choose which one scores an
answer, and in the \emph{Who decides?} view (Section~\ref{sec:ui})
shows how the choice reorders the engines.

\section{Lineage, What-If Evaluation and Labels}
\label{sec:lineage}

\begin{figure*}[t]
\centering
\includegraphics[width=\textwidth]{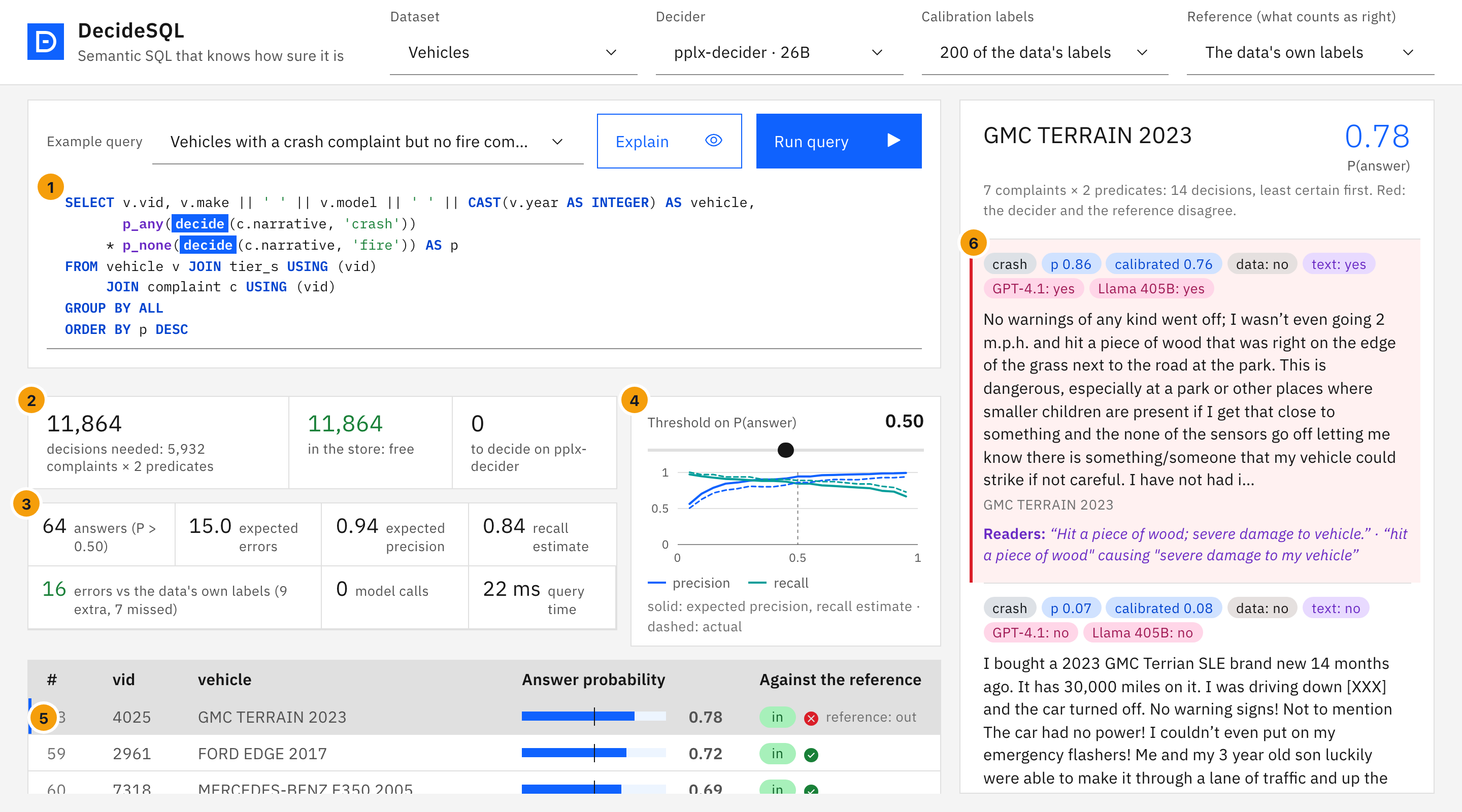}
\Description{Screenshot of the Ask view: a SQL query with two decide predicates, the Explain summary, answer statistics with a threshold chart, the table of answers, and the lineage panel of the GMC Terrain with the complaint text and every reader's answer.}
\caption{The Ask view on the running example. \co{1} The query of
Figure~\ref{fig:sql}; \co{2} \sql{Explain}: the decisions it needs, all
in the store; \co{3} the answers with their expected errors, expected
precision and recall estimate, and their errors against the reference; \co{4} the threshold
on answer probabilities, expected (solid) against actual (dashed); \co{5}
an answer that the complaint form contradicts; \co{6} its lineage, least
certain decision first, with every reference's label.}
\label{fig:ask}
\end{figure*}

SQL computes an answer probability, but the interface also needs to ask
what the answers would be under a different decider, map, reference or
set of labels, and which decision a label would help most. Rerunning
SQL for each question would cost a full query per click, or per
candidate label. This section describes how \db answers these questions
from a compiled form of the lineage instead.

\para{Compiled lineage.}
\db does not derive lineage from an arbitrary query. Each query
template of \bench, whose answers have read-once lineage, comes with
lineage queries, and \db extracts its lineage once with that SQL, which returns, for each literal of the formula,
the pairs of a candidate answer and an \emph{item}, the row that holds
a text, whose decision is an event of that literal. It then stores the lineage as parallel integer arrays
with one entry per event occurrence: the answer it belongs to, its
literal, its item and its predicate, plus a sign per literal for
existential or negated quantification. An \emph{assignment} gives every
item and predicate a value: a decider's calibrated probability, a
reference's label, or a mix in which labeled events take their labels.
Under an assignment, the probability of every answer takes three array
operations: gather the values of the events, sum $\log(1-p)$ per answer
and literal in one grouped sum, and multiply the literal factors per
answer. Counts, \sql{HAVING} and top-$k$ queries use the same arrays
with sums in place of products. The compiled lineage and the SQL agree
to within $\MaxDiffSqlArrays$ on every set query of \bench. The planner
of the interface evaluates the compiled form, and our study used the
same representation to score every engine on every query of its
benchmark.

\para{Decision rules.}
An answer set can be formed from decisions in more than one way, and
the lineage arrays evaluate each of them. \emph{As-is} thresholds every
decision at 0.5 and evaluates the query over the resulting world; this
is what an engine that does not keep probabilities does. \emph{Tuned}
thresholds every calibrated decision at one threshold per query, chosen
among quantiles of the query's probabilities to minimize the expected
errors of the answer. \emph{Late} keeps the probabilities to the end and
returns the answers with $P_t > 1/2$, as a probabilistic database
would. In our study, deciding late was no better than a tuned threshold
for queries that return sets, and no rule won on every query
shape~\cite{hassanzadeh2027decidebench}. Carrying probabilities through
a query therefore rarely changes its answers. What it adds is an
estimate of how many answers are wrong, and of which decisions to
check.

\para{The label planner.}
When an answer depends on hundreds of decisions, a person cannot label
them all, and labeling the most uncertain decisions, as a confidence
band or uncertainty sampling~\cite{settles2009active} would, often
spends labels on decisions that cannot change the answer. The planner instead
asks how much a label on event $e$ would reduce the expected error of
the answer $t$ whose lineage contains it. Write $L(P) = \min(P, 1-P)$ for
the expected error of deciding $t$ at $1/2$. Let $l$ be the literal of
$e$, $F$ the product of the factors of the other literals of $t$, and
$P_{l\setminus e} = 1 - \prod_{e' \neq e}(1-p_{e'})$ the probability of
$l$'s disjunction without $e$. If $e$ is labeled yes, the answer's
probability becomes $P^1 = F$ for an existential literal and $0$ for a
negated one; if it is labeled no, it becomes $P^0 = F \cdot
P_{l\setminus e}$ or $F \cdot (1 - P_{l\setminus e})$. The expected gain
of labeling $e$ is
\[
g(e) \;=\; L(P_t) \;-\; \big(\, p_e\, L(P^1) + (1-p_e)\, L(P^0) \,\big),
\]
which the lineage arrays compute for every event at once, from the
per-literal sums of $\log(1-p)$ with the event's own term removed. The
planner proposes the event with the largest gain, shows its text, the
answer it affects and every reference's label, and after the label
arrives sets the item's value to it and recomputes all gains. An item
in the lineage of several answers is proposed when one of its
occurrences has the largest gain, and its label then applies to every
answer it belongs to. (The study's planner selected in four batched
rounds and set only the selected occurrences~\cite{hassanzadeh2027decidebench}.) The rule is greedy and
myopic, a one-step value-of-information criterion in the spirit of
probabilistic data cleaning~\cite{cheng2008cleaning} and crowd-powered
query processing~\cite{parameswaran2012crowdscreen}. Per-tuple
pricing~\cite{kim2026plans} ranks decisions instead by their uncertainty
times their influence on the output. In our study, per-tuple prices did
slightly better on most queries, and the planner's criterion did far
better where answers rest on many uncertain decisions, which gave it the
lower error overall~\cite{hassanzadeh2027decidebench}.

\section{The Interface}
\label{sec:ui}

\begin{figure*}[t]
\centering
\includegraphics[width=\textwidth]{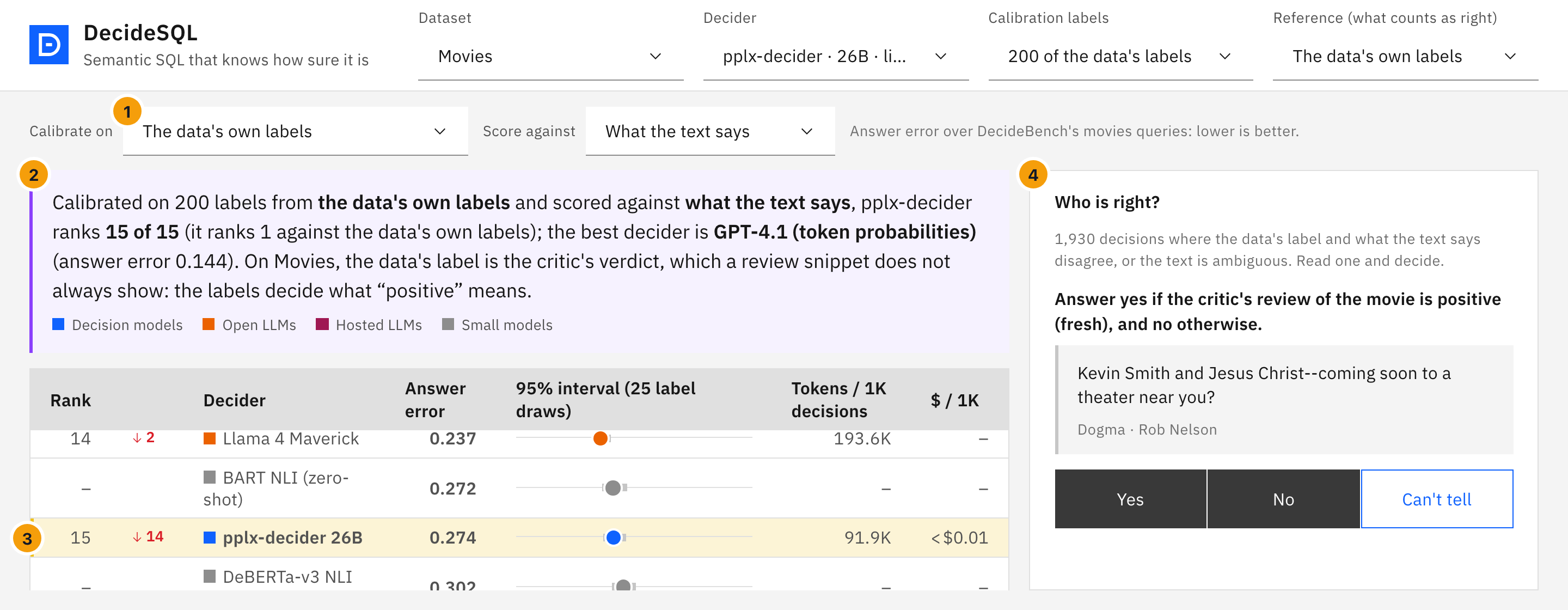}
\Description{Screenshot of the Who decides view: selectors for calibration labels and reference, a leaderboard of engines with error intervals and cost, and a voting panel that shows a disputed movie review.}
\caption{Who decides? \co{1} The source of calibration labels and the
reference; \co{2} calibrated on the critics' verdicts but scored against
what the text says, pplx-decider falls from first to last of \NEngines
engines on movie reviews; \co{3} its row; \co{4} users judge a disputed
review themselves.}
\label{fig:who}
\end{figure*}

The interface makes the components of the previous sections visible.
A top bar selects the four settings that a probability in \db depends
on: the dataset, the decider, the source of calibration labels, and the
reference that answers are scored against. Four views, one per
question a user of a semantic engine might ask, share that bar. The
interface is plain HTML and JavaScript modules served by the package,
with no build step, on IBM's Carbon design system; a server on aiohttp
exposes the operations of each view as a JSON API. A scripted tour plays
every view with captions, and the screenshots of this section are taken
from it.

\para{Ask: how sure is the answer, and why is it an answer?}
The Ask view (Figure~\ref{fig:ask}) runs a query and explains it. Before
running, \sql{Explain} \co{2} shows the decisions the query needs, how
many are stored, and what all of them would cost. After running, the view shows the
answers \co{3} with their expected errors, expected precision and recall estimate; the
running example returns \AskAnswers vehicles with about \AskExpErrors
expected errors. A threshold slider \co{4} trades expected precision for
the recall estimate and plots both next to the actual values against the
reference. An answer that rests on a missing decision is shown as
unknown and left out of these numbers. Clicking an answer \co{5} opens its lineage \co{6}: every
decision behind it, least certain first, with the decider's raw and
calibrated probabilities and the label of every reference. The panel
lists every text of the answer, which is the lineage of the example
queries; for a query with other joins, filters or grouping, it shows
none. The GMC
Terrain in the figure is an answer because pplx-decider reads ``I
wasn't even going 2~m.p.h.\ and hit a piece of wood'' as a crash. The
complaint form says there was no crash, while both readers of the text
say there was. Against the data's labels the answer is an error, and
switching the reference to the text lowers the query's errors from
\AskErrData to \AskErrText, without a model call.

\begin{figure}[t]
\centering
\includegraphics[width=\columnwidth]{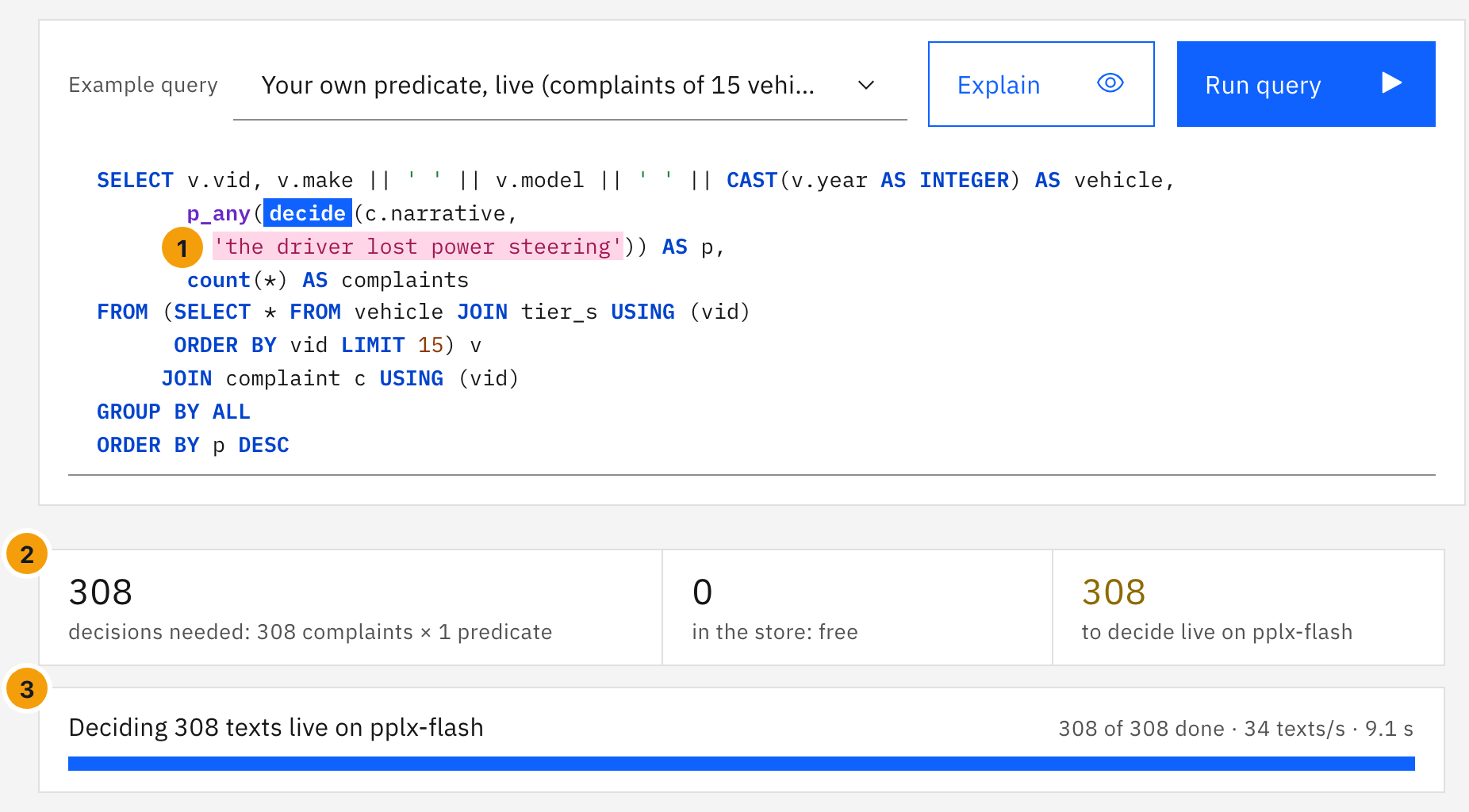}
\Description{Screenshot of a query whose predicate is a phrase typed by the user, Explain reporting that none of its decisions is stored, and the progress bar of the live decisions.}
\caption{A predicate of the user's own. \co{1} A phrase as a predicate;
\co{2} none of its \LiveDecisions decisions is stored; \co{3} a decision
model decides them live, and a rerun makes no model call.}
\label{fig:live}
\end{figure}

\begin{figure*}[t]
\centering
\includegraphics[width=0.46\textwidth]{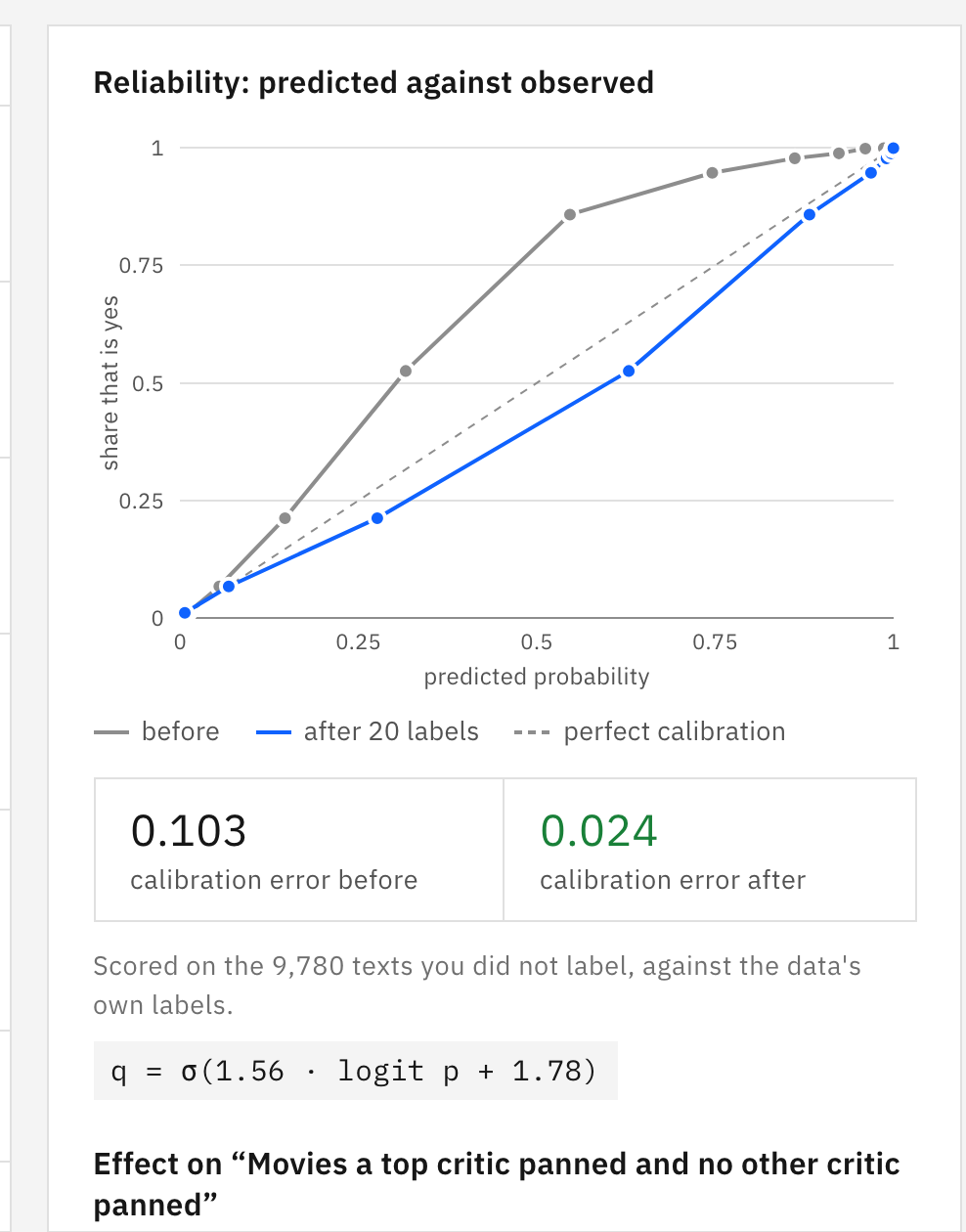}\hspace{0.04\textwidth}%
\includegraphics[width=0.46\textwidth]{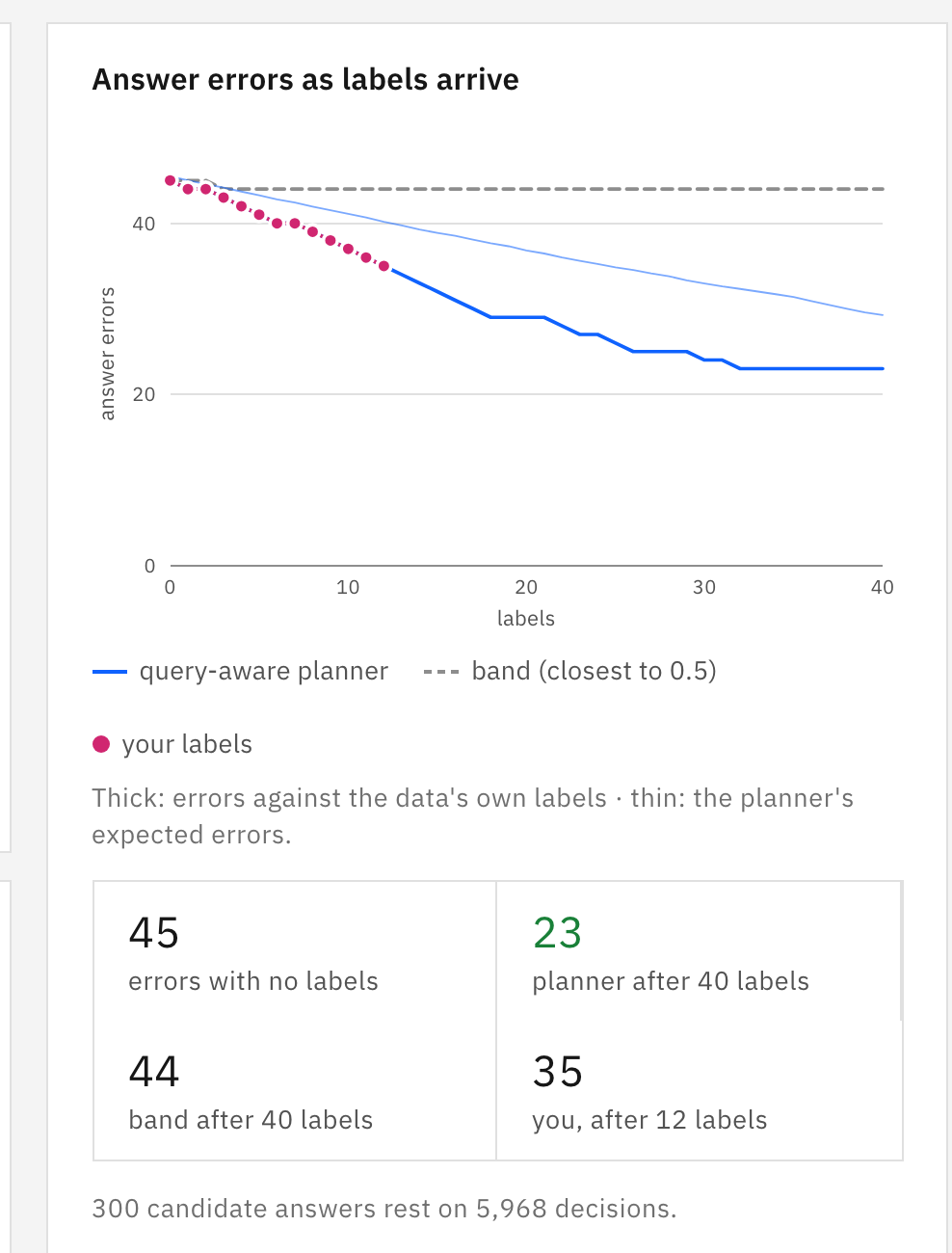}
\Description{Two screenshots side by side. Left: a reliability diagram before and after a Platt map fit on 20 labels, with the calibration errors. Right: answer errors as labels arrive, for the query-aware planner, a confidence band and the user's own labels.}
\caption{(a) Calibrating a predicate with 20 labels: reliability before
and after, scored on the texts the user did not label. (b) The label
planner on vehicles with a complaint that reports a tow: answer errors
as labels arrive, for the planner, a band around 0.5, and the user.}
\label{fig:panels}
\end{figure*}

\para{Your own predicate: decide live, calibrate with a few labels.}
Any phrase is a predicate (Figure~\ref{fig:live}). \sql{Explain} finds
none of its decisions in the store, the prefetch decides them on the
configured live decider, and the query runs again with no model call. To
calibrate a predicate, the view draws 20 texts across the decider's
probabilities, the user labels them, and the engine fits a map; the
reliability diagram, the answers and their errors update at once from
stored decisions (Figure~\ref{fig:panels}a). On movie reviews, \CalLabels
labels lower elephant-1's calibration error from \CalEceBefore to
\CalEceAfter. A second draw of 20 labels can make the map worse, which
shows users why the engine defaults to 200.

\para{Who decides? The reference reorders the engines.}
The leaderboard (Figure~\ref{fig:who}) ranks \NEngines engines, the
three decision models and the open and hosted LLM setups of our study,
by their answer error over \bench's queries. Each engine is calibrated
with 200 labels, and its row shows an interval over 25 draws of those
labels and the tokens and dollars it spent. The user picks the source
of calibration labels and the reference \co{1}. On movie reviews,
calibrated and scored with the critics' own verdicts, pplx-decider
ranks first. Scored against what the text says, it ranks last
\co{2}\co{3}: a critic's verdict is not always visible in a one-line
snippet, and the decision model's answers agree with the verdict where
the snippet does not state it. Calibrated on the text reference instead, it returns to rank
\MovRankText. Beside the leaderboard, users judge texts on which the
data's label and the text reference disagree \co{4}, and then see both
labels, the readers' reasons and the models' answers.

\para{Label where it matters.}
The planner view (Figure~\ref{fig:panels}b) runs the planner of
Section~\ref{sec:lineage} on a set query. For vehicles with a complaint
that reports a tow, \PlanAnswers candidate answers rest on
\PlanDecisions decisions. The planner proposes a decision with its text
and the answer it affects; the user labels it, or lets the reference's
label stand, and the answer probabilities and the error curves update.
After \PlanBudget labels, the planner has cut the answer's errors by
about half, while labeling the decisions closest to 0.5 leaves them
almost unchanged.

\section{Evaluation}
\label{sec:eval}

We evaluate the engine on \bench~\cite{hassanzadeh2027decidebench}, the
benchmark of our study, whose \NInstances queries over vehicle
complaints, movie reviews and product reviews combine many decisions
through joins, quantifiers, negation and aggregates. The evaluation
answers four questions:
\begin{itemize}
\item What does \db add to the latency of a query, and how fast does it
  decide live (Section~\ref{sec:eval-latency})?
\item Does \sql{Explain} predict the decisions a query needs
  (Section~\ref{sec:eval-explain})?
\item How far can the answer probabilities be trusted
  (Section~\ref{sec:eval-trust})?
\item What did the study that used \db as its testbed find about
  decision models (Section~\ref{sec:eval-study})?
\end{itemize}

\para{Setup.}
We run \db on a laptop with an Apple M4 Max and DuckDB \DuckVersion, with
the engine's default of two DuckDB threads, over all \NAllQueries
queries of \bench. The \NSetQueries queries that return sets are
written as SQL that computes each answer's probability from its lineage
with \sql{p\_any} and \sql{p\_none} (Section~\ref{sec:model}); the
count, \sql{HAVING} and top-$k$ queries, as SQL that computes the
expected count and its variance per group (the tail probability that a
\sql{HAVING} answer also needs comes from the lineage component). The decider is
pplx-decider~\cite{perplexity2026decider}, the best decision model of
the study, with its recorded decisions and a Platt map fit on 200 labels
per predicate from the reference the answers are scored against. A
latency is the median of repeated runs after a warm-up run, on the
released code; the live run of Section~\ref{sec:eval-latency} dates
from 13 November 2026.

\subsection{Latency and Live Decisions}
\label{sec:eval-latency}

\begin{figure}[t]
\centering
\includegraphics[width=\columnwidth]{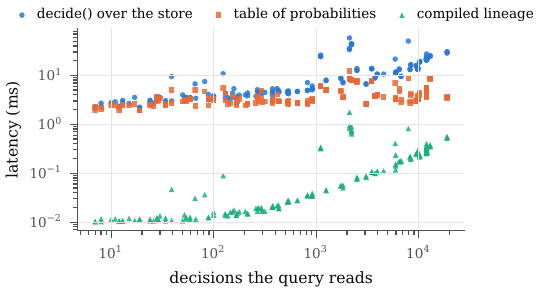}
\Description{Log-log scatter plot of latency in milliseconds against the number of decisions a query reads, for SQL with decide over the store, SQL over a table of probabilities, and compiled lineage. The first two stay between about 2 and 60 milliseconds; compiled lineage stays between 0.01 and 2 milliseconds.}
\caption{Latency of every \bench set query against the number of
decisions it reads: SQL with \sql{decide} over the decision store, the
same SQL over a materialized table of the same probabilities, and the
compiled lineage of Section~\ref{sec:lineage}.}
\label{fig:latency}
\end{figure}

The first question is what the \sql{decide} functions cost once the
decisions are stored, since that is the cost of every rerun, every
change of reference and every query over recorded decisions. We compare
each query with the same SQL over a materialized table of its
probabilities, which a probabilistic database that stored the decisions
with the data would read. Over the store, queries take a few
milliseconds up to a few thousand decisions, and no query of \bench
takes more than \SqlMsMaxAll ms (Figure~\ref{fig:latency}). The median
query is \UdfOverheadMedian times slower than over the table; the
difference is the cost of passing each row's text to the function,
hashing it and looking it up. The slowest queries return pairs of
texts by joining the complaint table with itself and have more than ten
thousand candidate answers each; the lineage of each pair is still
read-once. The compiled lineage is two orders of magnitude faster than
SQL and evaluates any query in at most \ArraysMsMax ms, fast enough to
re-evaluate an answer for every candidate label of the planner.

Live decisions cost far more than stored ones, which is why the store
matters. With two new predicates over the complaints of
\LiveVehicles vehicles, the laptop decider made \LiveNliDecisions
decisions, one packed request per text, at about \LiveNliRate decisions
per second on the laptop's GPU, and rerunning the query made no model
call. A stored decision thus costs microseconds, where a live one costs
tens of milliseconds of model time on this decider and, on a hosted
model, money.

\takeaway{Over stored decisions, \db answers \bench's queries in
milliseconds, within a small factor of a table of probabilities. The
compiled lineage is fast enough for interactive what-if questions, and
the store turns the cost of a decision into a one-time cost.}

\subsection{Explain}
\label{sec:eval-explain}

\sql{Explain} is useful only if its count is right, so we compare the
decisions it reports with the distinct decisions that a run of the same
query asks the store for. The two are equal on all \ExplainExact queries
of \bench, as Section~\ref{sec:exec} argues for queries that carry
probabilities to their answers. The probe costs about the same as a run
over the store, because it executes the same plan with placeholder
probabilities. For a query over decisions that are not stored,
\sql{Explain} therefore costs milliseconds, while the query it describes
may cost dollars: \$\AskUsdGPT on GPT-4.1 for the running example.

\takeaway{\sql{Explain} predicts exactly the decisions of every query
that computes answer probabilities or expected counts, at the cost of a
run over the store.
Queries that filter on one decision before asking another get only an
approximate count.}

\subsection{How Far Answer Probabilities Can Be Trusted}
\label{sec:eval-trust}

\begin{figure}[t]
\centering
\includegraphics[width=\columnwidth]{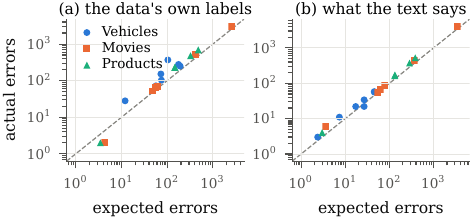}
\Description{Two log-log scatter plots of actual against expected errors per domain and template, against the data's labels and against the text. Most points lie on or slightly above the diagonal.}
\caption{Expected against actual errors of the answers of \bench's set
queries at threshold 0.5, pooled per domain and query template, with
calibration labels and scoring from (a) the data's own labels and (b)
the text reference. Points above the diagonal: more errors than the
answer probabilities predict.}
\label{fig:trust}
\end{figure}

Answer probabilities let \db say how many of its answers are likely
wrong, but only as far as calibration and independence hold. We
therefore compare, for every set query, the expected number of errors
of its answers at threshold 0.5 with the actual number against the
reference whose labels calibrated it. Figure~\ref{fig:trust} shows that
the expectations track the actual errors over three orders of
magnitude, and that they are optimistic: pooled over all queries, the
actual errors exceed the expected ones by a factor of \RatioDataAll
against the data's labels and \RatioTextAll against the text. The gap
is largest for vehicle complaints scored against the form, the
reference that the narratives support least. Count queries show the
same effect in their intervals: the 95\% intervals $\sum p \pm
1.96\sqrt{\sum p(1-p)}$ contain the reference count in \CountCoverage
of the groups.

These results agree with our study, which found that decisions about
one answer are correlated, and that modeling the correlation with a
random effect per answer corrects the expected errors but barely
changes the answers~\cite{hassanzadeh2027decidebench}. \db therefore
keeps independence for evaluation, which keeps every answer probability
a SQL aggregate, and shows the expected errors next to the actual
errors whenever a reference is available, so that the user sees the
gap.

\takeaway{Answer probabilities computed under independence track the
errors of an answer, but they are optimistic, by about a fifth to a
third overall and by more where the text supports the reference weakly.
An engine should present them next to the actual errors on a reference,
as \db does, rather than as guarantees.}

\subsection{\db as a Testbed}
\label{sec:eval-study}

\begin{table}[t]
\caption{Answer error (lower is better) of engines on \bench, averaged
over the templates of each domain, with 200 calibration labels per
predicate from the reference that scores them: the data's own labels
(Data) or what the text says (Text). Means over 25 draws of the labels,
each engine with its best decision rule; best in each column in bold.
$t$: probabilities from tokens. A subset of the leaderboard of
Figure~\ref{fig:who}, whose \NEngines ranked engines leave out baselines
such as the DeBERTa NLI model of the laptop decider; details
in~\cite{hassanzadeh2027decidebench}.}
\label{tab:study}
\small
\setlength{\tabcolsep}{3.2pt}
\begin{tabular*}{\columnwidth}{@{\extracolsep{\fill}}l cc cc cc@{}}
\toprule
& \multicolumn{2}{c}{Vehicles} & \multicolumn{2}{c}{Movies} & \multicolumn{2}{c}{Products} \\
\cmidrule(lr){2-3}\cmidrule(lr){4-5}\cmidrule(l){6-7}
Engine & Data & Text & Data & Text & Data & Text \\
\midrule
\gentable{leaderboard}
\bottomrule
\end{tabular*}
\end{table}

The study used \db as its testbed. Because every decision was
recorded, each of its comparisons changed only the decider, and every
experiment could be replayed offline at no cost. We summarize the
findings that bear on the design of the system and refer to the study
for the details~\cite{hassanzadeh2027decidebench}.

\para{Decision models are good deciders.}
Against the data's own labels, the best decision model had the lowest
answer error in every domain (Table~\ref{tab:study}), \EngGainMin to
\EngGainMax fewer errors than the best open-weight LLM, and neither
hosted LLMs nor small models trained on the same labels beat it. The
LLMs closest to it in accuracy cost \CostRatioMin to \CostRatioMax times
as much at list prices. Against what the text says, it kept its lead on
vehicle complaints and was within noise of the best LLM engine on product reviews. On movie reviews, three
LLM engines moved slightly ahead, within noise, where the decision
model's answers follow the critic's verdict although the snippet does
not state it.
Which engine is best thus depends on what the user means by a predicate,
which is why \db makes the reference a setting rather than a constant.

\para{Escalating to an LLM rarely helps.}
Cascades send uncertain decisions to an LLM and take its answer as
final. The study sent each LLM the decisions with the largest expected
effect on the answer, chosen by the planner's criterion in rounds, and
replayed the answers through \db. Taken as final, they made answers
worse in most combinations of LLM and domain under either reference,
in \EscGoldWorse of \EscCellsAll against the data's labels. Resolving
the same decisions with the reference's labels instead cut the error by
\EscPeopleMin to \EscPeopleMax, an idealized stand-in for a person who
labels them. This is why \db's planner asks for
labels from the reference rather than for LLM calls.

\para{Where labels go matters.}
For answers that depend on many decisions, choosing the decisions to
label by the planner's criterion cut the error of a confidence band,
which labels the decisions closest to 0.5, by \SelMCutSixteenHundred at
1,600 labels on vehicle complaints.

\takeaway{On \bench, decision models answered as accurately as the best
LLMs at a small fraction of their cost, the reference decided which
engine looked best, and labels chosen by their effect on the answer
helped far more than escalation to an LLM.}

\section{Related Work}
\label{sec:related}

\para{Semantic query engines.}
LOTUS~\cite{patel2024lotus} defines semantic operators over tables,
Palimpzest~\cite{liu2024palimpzest} and its optimizer
Abacus~\cite{russo2026abacus} choose models and implementations per
operator, DocETL~\cite{shankar2025docetl} rewrites document pipelines
with agents, FlockMTL~\cite{dorbani2025flockmtl} adds LLM functions to
DuckDB, and cloud warehouses expose similar functions over hosted
LLMs~\cite{bigquery_aisql,liskowski2026cortex,databricks_aifunctions}.
ThalamusDB~\cite{trummer2025thalamusdb} answers natural-language
predicates approximately with zero-shot models and labels it requests
from the user, and its result bounds are the closest prior notion of an
engine that knows how sure it is. SemBench compares such
engines~\cite{lao2025sembench}. These systems return rows decided by a
model and, when they offer guarantees, state them relative to an LLM
oracle~\cite{patel2024lotus,zeighami2025bargain}. \db differs in
returning calibrated probabilities to the query, in making the
reference explicit and selectable, and in storing every decision.
DeciDB~\cite{mai2026decidb} shares \db's base system and SQL keyword but
not its problem: its \sql{DECIDE} clause assigns values to decision
variables over a query's rows under constraints and an objective, and
hands the resulting optimization problem to a solver.

\para{Decision models.}
Jev~\cite{typesafe2026jev} introduced the decision-model interface as a
closed service, and open-weight models
followed~\cite{baselabs2026elephant,perplexity2026decider,perplexity2026deciderflash}.
Two concurrent papers use them in query processing. JevDB~\cite{wang2026jevdb}
prunes candidate pairs with semijoin reduction and semantic Bloom
filters, decides the rest with Jev, and escalates a probability band to
an LLM. Kim~\cite{kim2026plans} prices each decision by its contribution
to the output and relates plan quality to the dichotomy of
tuple-independent databases, without an engine. \db is a complete
engine on open models, keeps the probabilities to the answer, and
calibrates them against a reference rather than taking them as given.

\para{Probabilistic databases and lineage.}
Probabilistic databases give queries over uncertain tuples a
possible-worlds semantics~\cite{suciu2011pdb}. Over tuple-independent
tables, a query is either computable by a safe plan or
\#P-hard~\cite{dalvi2004efficient,dalvi2012dichotomy}, also with
negation~\cite{fink2016negation}, and read-once lineage can be evaluated
in polynomial time~\cite{sen2010readonce}. MystiQ~\cite{boulos2005mystiq},
Trio~\cite{widom2005trio,benjelloun2008uldb},
MayBMS~\cite{huang2009maybms}, SPROUT~\cite{olteanu2009sprout} and
ProvSQL~\cite{senellart2018provsql} built systems on these results.
MCDB~\cite{jampani2008mcdb} generates uncertain values on demand from
stochastic models, as \db generates decisions from decision models, and
DeepDive~\cite{shin2015deepdive} outputs calibrated marginal
probabilities from statistical inference and checks them with
calibration plots. Recent work takes input probabilities from LLMs.
Saadeh and Senellart~\cite{saadeh2026preserving} share \db's premise:
they keep an LLM's distribution over the values of an attribute it adds to a
table, rather than its top value, as mutually exclusive events in
ProvSQL, and show that queries over the top values miss answers. Their
probabilities are the LLM's own, which they note are not calibrated,
and their demonstration computes them before any query.
OrLog~\cite{hoveyda2026orlog} treats LLM scores as probabilistic facts,
and possible worlds have modeled the run-to-run variation of semantic
queries~\cite{hassanzadeh2026variance}.
\db adds lazy materialization by a model, at a cost the engine
estimates before paying, and calibration relative to a chosen reference.
Its planner follows work that spends a budget of cleaning or human
answers where the answer needs them~\cite{cheng2008cleaning,parameswaran2012crowdscreen,marcus2011qurk},
with calibrated model probabilities as the prior and lineage as the
measure of influence.

\para{Expensive predicates, caching and cascades.}
Optimizers have long treated user-defined predicates as expensive,
placing them in a plan by cost and selectivity~\cite{hellerstein1993predicate}
and caching their results across invocations~\cite{hellerstein1996caching};
the decision store is such a cache, keyed by content and persistent
across queries and sessions. Video and ML analytics screen expensive
model predicates with cheap
proxies~\cite{kang2017noscope,lu2018probabilistic,kang2020supg}, and
LLM cascades carry the idea to text~\cite{patel2024lotus,zeighami2025bargain,chung2026proxy}.
In \db a cascade is one more decider, so it can be compared with the
decision model it extends, against a reference it did not produce.

\section{Conclusion}
\label{sec:conclusion}

\db treats a semantic predicate as a probabilistic relation whose
probabilities a decision model supplies on demand. A store of decisions
keyed by content makes reruns free, and a probe run tells the user what
a query will cost before it runs. Probabilities are calibrated against a reference the
user chooses, answer probabilities are ordinary SQL aggregates, and
lineage tells the engine which labels would improve an answer most. On
\bench, the engine answers queries over stored decisions in
milliseconds, predicts the decisions of every benchmark query exactly, and shows
how far its answer probabilities can be trusted. In the study it served
as the testbed for, decision models answered as accurately as the best
LLMs at a fraction of their cost, and the choice of reference decided
which engine looked best. \ifcodepublic\db and its data are open source at \codeurl.\else\db and its data will be released as open source.\fi

\bibliographystyle{ACM-Reference-Format}
\bibliography{citation}


\begin{thebibliography}{49}

%%% except for \shownote{} and \showURL{}.  The latter does
%%% not use final punctuation, in order to avoid confusing it with
%%% the Web address.

\ifx \showCODEN    \undefined \def \showCODEN     #1{\unskip}     \fi
\ifx \showISBNx    \undefined \def \showISBNx     #1{\unskip}     \fi
\ifx \showISBNxiii \undefined \def \showISBNxiii  #1{\unskip}     \fi
\ifx \showISSN     \undefined \def \showISSN      #1{\unskip}     \fi
\ifx \showLCCN     \undefined \def \showLCCN      #1{\unskip}     \fi
\ifx \shownote     \undefined \def \shownote      #1{#1}          \fi
\ifx \showarticletitle \undefined \def \showarticletitle #1{#1}   \fi
\ifx \showURL      \undefined \def \showURL       {\relax}        \fi
% invisible to TeX
\providecommand\bibfield[2]{#2}
\providecommand\bibinfo[2]{#2}
\providecommand\natexlab[1]{#1}
\providecommand\showeprint[2][]{arXiv:#2}
\makeatletter
\@ifundefined{NAT@parse@date}{}{\let\NAT@parse@date@orig\NAT@parse@date}
\@ifundefined{NAT@parse@date}{}{\def\NAT@parse@date#1#2#3#4#5#6@@{\NAT@parse@date@orig#1#2#3#4#5#6@@\def\NAT@tempyear{0000}\def\NAT@tempexlab{{?}}\ifx\NAT@year\NAT@tempyear\ifx\NAT@exlab\NAT@tempexlab\def\NAT@date{[n.\,d.]}\else\edef\NAT@date{[n.\,d.]\NAT@exlab}\fi\fi}}
\makeatother

\bibitem[{Base Labs}(2026)]%
        {baselabs2026elephant}
\bibfield{author}{\bibinfo{person}{{Base Labs}}.}
  \bibinfo{year}{2026}\natexlab{}.
\newblock \bibinfo{title}{{Mammoth-1} and {Elephant-1}: Frontier Decision
  Models}.
\newblock \bibinfo{howpublished}{Base Labs (Baseten) technical report, 21
  October 2026}.
\newblock
\newblock
\shownote{\url{https://labs.baseten.co/articles/mammoth-1-and-elephant-1-frontier-decision-models}.
  Accessed 8 November 2026}.


\bibitem[Benjelloun et~al\mbox{.}(2008)]%
        {benjelloun2008uldb}
\bibfield{author}{\bibinfo{person}{Omar Benjelloun}, \bibinfo{person}{Anish
  Das~Sarma}, \bibinfo{person}{Alon Halevy}, \bibinfo{person}{Martin Theobald},
  {and} \bibinfo{person}{Jennifer Widom}.} \bibinfo{year}{2008}\natexlab{}.
\newblock \showarticletitle{Databases with Uncertainty and Lineage}.
\newblock \bibinfo{journal}{\emph{The VLDB Journal}} \bibinfo{volume}{17},
  \bibinfo{number}{2} (\bibinfo{year}{2008}), \bibinfo{pages}{243--264}.
\newblock
\href{https://doi.org/10.1007/s00778-007-0080-z}{doi:\nolinkurl{10.1007/s00778-007-0080-z}}


\bibitem[Boulos et~al\mbox{.}(2005)]%
        {boulos2005mystiq}
\bibfield{author}{\bibinfo{person}{Jihad Boulos}, \bibinfo{person}{Nilesh
  Dalvi}, \bibinfo{person}{Bhushan Mandhani}, \bibinfo{person}{Shobhit Mathur},
  \bibinfo{person}{Christopher R{\'e}}, {and} \bibinfo{person}{Dan Suciu}.}
  \bibinfo{year}{2005}\natexlab{}.
\newblock \showarticletitle{{MYSTIQ}: A System for Finding More Answers by
  Using Probabilities}. In \bibinfo{booktitle}{\emph{Proceedings of the 2005
  ACM SIGMOD International Conference on Management of Data}}.
  \bibinfo{pages}{891--893}.
\newblock
\href{https://doi.org/10.1145/1066157.1066277}{doi:\nolinkurl{10.1145/1066157.1066277}}


\bibitem[Cheng et~al\mbox{.}(2008)]%
        {cheng2008cleaning}
\bibfield{author}{\bibinfo{person}{Reynold Cheng}, \bibinfo{person}{Jinchuan
  Chen}, {and} \bibinfo{person}{Xike Xie}.} \bibinfo{year}{2008}\natexlab{}.
\newblock \showarticletitle{Cleaning Uncertain Data with Quality Guarantees}.
\newblock \bibinfo{journal}{\emph{Proceedings of the VLDB Endowment}}
  \bibinfo{volume}{1}, \bibinfo{number}{1} (\bibinfo{year}{2008}),
  \bibinfo{pages}{722--735}.
\newblock
\href{https://doi.org/10.14778/1453856.1453935}{doi:\nolinkurl{10.14778/1453856.1453935}}


\bibitem[Chung et~al\mbox{.}(2026)]%
        {chung2026proxy}
\bibfield{author}{\bibinfo{person}{Yeounoh Chung}, \bibinfo{person}{Rushabh
  Desai}, \bibinfo{person}{Jian He}, \bibinfo{person}{Yu Xiao},
  \bibinfo{person}{Thibaud Hottelier}, \bibinfo{person}{Yves-Laurent Kom~Samo},
  \bibinfo{person}{Pushkar Khadilkar}, \bibinfo{person}{Xianshun Chen},
  \bibinfo{person}{Sam Idicula}, \bibinfo{person}{Fatma {\"O}zcan},
  \bibinfo{person}{Alon Halevy}, {and} \bibinfo{person}{Yannis
  Papakonstantinou}.} \bibinfo{year}{2026}\natexlab{}.
\newblock \showarticletitle{100x Cost \& Latency Reduction: Performance
  Analysis of {AI} Query Approximation using Lightweight Proxy Models}.
\newblock \bibinfo{journal}{\emph{Proceedings of the ACM on Management of
  Data}} \bibinfo{volume}{4}, \bibinfo{number}{3} (\bibinfo{year}{2026}),
  \bibinfo{pages}{1--23}.
\newblock
\href{https://doi.org/10.1145/3802002}{doi:\nolinkurl{10.1145/3802002}}


\bibitem[Dalvi and Suciu(2004)]%
        {dalvi2004efficient}
\bibfield{author}{\bibinfo{person}{Nilesh Dalvi} {and} \bibinfo{person}{Dan
  Suciu}.} \bibinfo{year}{2004}\natexlab{}.
\newblock \showarticletitle{Efficient Query Evaluation on Probabilistic
  Databases}. In \bibinfo{booktitle}{\emph{Proceedings of the 30th
  International Conference on Very Large Data Bases (VLDB)}}.
  \bibinfo{pages}{864--875}.
\newblock
\href{https://doi.org/10.1016/B978-012088469-8.50076-0}{doi:\nolinkurl{10.1016/B978-012088469-8.50076-0}}


\bibitem[Dalvi and Suciu(2012)]%
        {dalvi2012dichotomy}
\bibfield{author}{\bibinfo{person}{Nilesh Dalvi} {and} \bibinfo{person}{Dan
  Suciu}.} \bibinfo{year}{2012}\natexlab{}.
\newblock \showarticletitle{The Dichotomy of Probabilistic Inference for Unions
  of Conjunctive Queries}.
\newblock \bibinfo{journal}{\emph{J. ACM}} \bibinfo{volume}{59},
  \bibinfo{number}{6} (\bibinfo{year}{2012}), \bibinfo{pages}{30:1--30:87}.
\newblock
\href{https://doi.org/10.1145/2395116.2395119}{doi:\nolinkurl{10.1145/2395116.2395119}}


\bibitem[{Databricks}(2026)]%
        {databricks_aifunctions}
\bibfield{author}{\bibinfo{person}{{Databricks}}.}
  \bibinfo{year}{2026}\natexlab{}.
\newblock \bibinfo{title}{Transform Unstructured Data Using {AI} Functions}.
\newblock \bibinfo{howpublished}{Databricks Documentation}.
\newblock
\newblock
\shownote{\url{https://docs.databricks.com/aws/en/large-language-models/ai-functions}.
  Accessed 25 October 2026}.


\bibitem[Dorbani et~al\mbox{.}(2025)]%
        {dorbani2025flockmtl}
\bibfield{author}{\bibinfo{person}{Anas Dorbani}, \bibinfo{person}{Sunny
  Yasser}, \bibinfo{person}{Jimmy Lin}, {and} \bibinfo{person}{Amine Mhedhbi}.}
  \bibinfo{year}{2025}\natexlab{}.
\newblock \showarticletitle{Beyond Quacking: Deep Integration of Language
  Models and {RAG} into {DuckDB}}.
\newblock \bibinfo{journal}{\emph{Proceedings of the VLDB Endowment}}
  \bibinfo{volume}{18}, \bibinfo{number}{12} (\bibinfo{year}{2025}),
  \bibinfo{pages}{5415--5418}.
\newblock


\bibitem[Fink and Olteanu(2016)]%
        {fink2016negation}
\bibfield{author}{\bibinfo{person}{Robert Fink} {and} \bibinfo{person}{Dan
  Olteanu}.} \bibinfo{year}{2016}\natexlab{}.
\newblock \showarticletitle{Dichotomies for Queries with Negation in
  Probabilistic Databases}.
\newblock \bibinfo{journal}{\emph{{ACM} Transactions on Database Systems}}
  \bibinfo{volume}{41}, \bibinfo{number}{1} (\bibinfo{year}{2016}),
  \bibinfo{pages}{4:1--4:47}.
\newblock


\bibitem[{Google Cloud}(2026)]%
        {bigquery_aisql}
\bibfield{author}{\bibinfo{person}{{Google Cloud}}.}
  \bibinfo{year}{2026}\natexlab{}.
\newblock \bibinfo{title}{Generative {AI} Overview}.
\newblock \bibinfo{howpublished}{Google Cloud BigQuery Documentation}.
\newblock
\newblock
\shownote{\url{https://docs.cloud.google.com/bigquery/docs/generative-ai-overview}.
  Accessed 25 October 2026}.


\bibitem[Hassanzadeh and Subramanian(2026)]%
        {hassanzadeh2026variance}
\bibfield{author}{\bibinfo{person}{Oktie Hassanzadeh} {and}
  \bibinfo{person}{Dharmashankar Subramanian}.}
  \bibinfo{year}{2026}\natexlab{}.
\newblock \bibinfo{title}{Same Query, Different Answer: Run-to-Run Variance in
  Semantic Query Processing}.
\newblock
\showeprint[arxiv]{2610.13823}
\urldef\tempurl%
\url{https://arxiv.org/abs/2610.13823}
\showURL{%
\tempurl}


\bibitem[Hassanzadeh et~al\mbox{.}(2026a)]%
        {hassanzadeh2027decidesql}
\bibfield{author}{\bibinfo{person}{Oktie Hassanzadeh}, \bibinfo{person}{Long
  Vu}, {and} \bibinfo{person}{Dharmashankar Subramanian}.}
  \bibinfo{year}{2026}\natexlab{a}.
\newblock \bibinfo{title}{{DecideSQL}: Semantic {SQL} That Knows How Sure It
  Is}.
\newblock
\newblock
\shownote{In preparation}.


\bibitem[Hassanzadeh et~al\mbox{.}(2026b)]%
        {hassanzadeh2027decidebench}
\bibfield{author}{\bibinfo{person}{Oktie Hassanzadeh}, \bibinfo{person}{Long
  Vu}, {and} \bibinfo{person}{Dharmashankar Subramanian}.}
  \bibinfo{year}{2026}\natexlab{b}.
\newblock \bibinfo{title}{Do Semantic Query Engines Need {LLMs}? {An}
  Experimental Study of Decision Models}.
\newblock
\newblock
\shownote{Under submission}.


\bibitem[Hellerstein and Naughton(1996)]%
        {hellerstein1996caching}
\bibfield{author}{\bibinfo{person}{Joseph~M. Hellerstein} {and}
  \bibinfo{person}{Jeffrey~F. Naughton}.} \bibinfo{year}{1996}\natexlab{}.
\newblock \showarticletitle{Query Execution Techniques for Caching Expensive
  Methods}. In \bibinfo{booktitle}{\emph{Proceedings of the 1996 {ACM} {SIGMOD}
  International Conference on Management of Data}}. \bibinfo{pages}{423--434}.
\newblock


\bibitem[Hellerstein and Stonebraker(1993)]%
        {hellerstein1993predicate}
\bibfield{author}{\bibinfo{person}{Joseph~M. Hellerstein} {and}
  \bibinfo{person}{Michael Stonebraker}.} \bibinfo{year}{1993}\natexlab{}.
\newblock \showarticletitle{Predicate Migration: Optimizing Queries with
  Expensive Predicates}. In \bibinfo{booktitle}{\emph{Proceedings of the 1993
  {ACM} {SIGMOD} International Conference on Management of Data}}.
  \bibinfo{pages}{267--276}.
\newblock


\bibitem[Hoveyda et~al\mbox{.}(2026)]%
        {hoveyda2026orlog}
\bibfield{author}{\bibinfo{person}{Mohanna Hoveyda}, \bibinfo{person}{Jelle
  Piepenbrock}, \bibinfo{person}{Arjen~P. de Vries}, \bibinfo{person}{Maarten
  de Rijke}, {and} \bibinfo{person}{Faegheh Hasibi}.}
  \bibinfo{year}{2026}\natexlab{}.
\newblock \showarticletitle{{OrLog}: Resolving Complex Queries with {LLMs} and
  Probabilistic Reasoning}. In \bibinfo{booktitle}{\emph{Advances in
  Information Retrieval: 48th European Conference on Information Retrieval
  (ECIR)}} \emph{(\bibinfo{series}{Lecture Notes in Computer Science})}.
  \bibinfo{pages}{98--114}.
\newblock
\href{https://doi.org/10.1007/978-3-032-21289-4_7}{doi:\nolinkurl{10.1007/978-3-032-21289-4_7}}


\bibitem[Huang et~al\mbox{.}(2009)]%
        {huang2009maybms}
\bibfield{author}{\bibinfo{person}{Jiewen Huang}, \bibinfo{person}{Lyublena
  Antova}, \bibinfo{person}{Christoph Koch}, {and} \bibinfo{person}{Dan
  Olteanu}.} \bibinfo{year}{2009}\natexlab{}.
\newblock \showarticletitle{{MayBMS}: A Probabilistic Database Management
  System}. In \bibinfo{booktitle}{\emph{Proceedings of the 2009 ACM SIGMOD
  International Conference on Management of Data}}.
  \bibinfo{pages}{1071--1074}.
\newblock
\href{https://doi.org/10.1145/1559845.1559984}{doi:\nolinkurl{10.1145/1559845.1559984}}


\bibitem[Jampani et~al\mbox{.}(2008)]%
        {jampani2008mcdb}
\bibfield{author}{\bibinfo{person}{Ravi Jampani}, \bibinfo{person}{Fei Xu},
  \bibinfo{person}{Mingxi Wu}, \bibinfo{person}{Luis~Leopoldo Perez},
  \bibinfo{person}{Christopher~M. Jermaine}, {and} \bibinfo{person}{Peter~J.
  Haas}.} \bibinfo{year}{2008}\natexlab{}.
\newblock \showarticletitle{{MCDB}: A {Monte Carlo} Approach to Managing
  Uncertain Data}. In \bibinfo{booktitle}{\emph{Proceedings of the 2008 {ACM}
  {SIGMOD} International Conference on Management of Data}}.
  \bibinfo{pages}{687--700}.
\newblock


\bibitem[Jo and Trummer(2024)]%
        {trummer2025thalamusdb}
\bibfield{author}{\bibinfo{person}{Saehan Jo} {and} \bibinfo{person}{Immanuel
  Trummer}.} \bibinfo{year}{2024}\natexlab{}.
\newblock \showarticletitle{{ThalamusDB}: Approximate Query Processing on
  Multi-Modal Data}.
\newblock \bibinfo{journal}{\emph{Proceedings of the ACM on Management of
  Data}} \bibinfo{volume}{2}, \bibinfo{number}{3} (\bibinfo{year}{2024}),
  \bibinfo{pages}{1--26}.
\newblock
\href{https://doi.org/10.1145/3654989}{doi:\nolinkurl{10.1145/3654989}}


\bibitem[Kang et~al\mbox{.}(2017)]%
        {kang2017noscope}
\bibfield{author}{\bibinfo{person}{Daniel Kang}, \bibinfo{person}{John Emmons},
  \bibinfo{person}{Firas Abuzaid}, \bibinfo{person}{Peter Bailis}, {and}
  \bibinfo{person}{Matei Zaharia}.} \bibinfo{year}{2017}\natexlab{}.
\newblock \showarticletitle{{NoScope}: Optimizing Neural Network Queries over
  Video at Scale}.
\newblock \bibinfo{journal}{\emph{Proceedings of the VLDB Endowment}}
  \bibinfo{volume}{10}, \bibinfo{number}{11} (\bibinfo{year}{2017}),
  \bibinfo{pages}{1586--1597}.
\newblock
\href{https://doi.org/10.14778/3137628.3137664}{doi:\nolinkurl{10.14778/3137628.3137664}}


\bibitem[Kang et~al\mbox{.}(2020)]%
        {kang2020supg}
\bibfield{author}{\bibinfo{person}{Daniel Kang}, \bibinfo{person}{Edward Gan},
  \bibinfo{person}{Peter Bailis}, \bibinfo{person}{Tatsunori Hashimoto}, {and}
  \bibinfo{person}{Matei Zaharia}.} \bibinfo{year}{2020}\natexlab{}.
\newblock \showarticletitle{Approximate Selection with Guarantees using
  Proxies}.
\newblock \bibinfo{journal}{\emph{Proceedings of the VLDB Endowment}}
  \bibinfo{volume}{13}, \bibinfo{number}{12} (\bibinfo{year}{2020}),
  \bibinfo{pages}{1990--2003}.
\newblock
\href{https://doi.org/10.14778/3407790.3407804}{doi:\nolinkurl{10.14778/3407790.3407804}}


\bibitem[Kim(2026)]%
        {kim2026plans}
\bibfield{author}{\bibinfo{person}{Kyoungmin Kim}.}
  \bibinfo{year}{2026}\natexlab{}.
\newblock \bibinfo{title}{When Plans Change Answers: Formalizing Cost-Accuracy
  Optimization for Semantic Queries}.
\newblock
\showeprint[arxiv]{2610.08089}
\urldef\tempurl%
\url{https://arxiv.org/abs/2610.08089}
\showURL{%
\tempurl}


\bibitem[Lao et~al\mbox{.}(2026)]%
        {lao2025sembench}
\bibfield{author}{\bibinfo{person}{Jiale Lao}, \bibinfo{person}{Andreas
  Zimmerer}, \bibinfo{person}{Olga Ovcharenko}, \bibinfo{person}{Tianji Cong},
  \bibinfo{person}{Matthew Russo}, \bibinfo{person}{Gerardo Vitagliano},
  \bibinfo{person}{Michael Cochez}, \bibinfo{person}{Fatma {\"O}zcan},
  \bibinfo{person}{Gautam Gupta}, \bibinfo{person}{Thibaud Hottelier},
  \bibinfo{person}{H.~V. Jagadish}, \bibinfo{person}{Kris Kissel},
  \bibinfo{person}{Sebastian Schelter}, \bibinfo{person}{Andreas Kipf}, {and}
  \bibinfo{person}{Immanuel Trummer}.} \bibinfo{year}{2026}\natexlab{}.
\newblock \showarticletitle{{SemBench}: A Benchmark for Semantic Query
  Processing Engines}.
\newblock \bibinfo{journal}{\emph{Proceedings of the VLDB Endowment}}
  \bibinfo{volume}{19}, \bibinfo{number}{8} (\bibinfo{year}{2026}),
  \bibinfo{pages}{1754--1767}.
\newblock
\href{https://doi.org/10.14778/3811243.3811249}{doi:\nolinkurl{10.14778/3811243.3811249}}


\bibitem[Liskowski et~al\mbox{.}(2026)]%
        {liskowski2026cortex}
\bibfield{author}{\bibinfo{person}{Pawe{\l} Liskowski},
  \bibinfo{person}{Benjamin Han}, \bibinfo{person}{Paritosh Aggarwal},
  \bibinfo{person}{Bowei Chen}, \bibinfo{person}{Boxin Jiang},
  \bibinfo{person}{Nitish Jindal}, \bibinfo{person}{Zihan Li},
  \bibinfo{person}{Aaron Lin}, \bibinfo{person}{Kyle Schmaus},
  \bibinfo{person}{Jay Tayade}, \bibinfo{person}{Weicheng Zhao},
  \bibinfo{person}{Anupam Datta}, \bibinfo{person}{Nathan Wiegand}, {and}
  \bibinfo{person}{Dimitris Tsirogiannis}.} \bibinfo{year}{2026}\natexlab{}.
\newblock \showarticletitle{{Cortex AISQL}: A Production {SQL} Engine for
  Unstructured Data}. In \bibinfo{booktitle}{\emph{Companion of the 2026
  International Conference on Management of Data (SIGMOD Companion '26),
  Industry Track}}. \bibinfo{pages}{400--412}.
\newblock
\href{https://doi.org/10.1145/3788853.3803093}{doi:\nolinkurl{10.1145/3788853.3803093}}


\bibitem[Liu et~al\mbox{.}(2025)]%
        {liu2024palimpzest}
\bibfield{author}{\bibinfo{person}{Chunwei Liu}, \bibinfo{person}{Matthew
  Russo}, \bibinfo{person}{Michael Cafarella}, \bibinfo{person}{Lei Cao},
  \bibinfo{person}{Peter~Baile Chen}, \bibinfo{person}{Zui Chen},
  \bibinfo{person}{Michael Franklin}, \bibinfo{person}{Tim Kraska},
  \bibinfo{person}{Samuel Madden}, \bibinfo{person}{Rana Shahout}, {and}
  \bibinfo{person}{Gerardo Vitagliano}.} \bibinfo{year}{2025}\natexlab{}.
\newblock \showarticletitle{{Palimpzest}: Optimizing {AI}-Powered Analytics
  with Declarative Query Processing}. In \bibinfo{booktitle}{\emph{Proceedings
  of the 15th Conference on Innovative Data Systems Research (CIDR)}}.
\newblock
\urldef\tempurl%
\url{https://vldb.org/cidrdb/papers/2025/p12-liu.pdf}
\showURL{%
\tempurl}


\bibitem[Lu et~al\mbox{.}(2018)]%
        {lu2018probabilistic}
\bibfield{author}{\bibinfo{person}{Yao Lu}, \bibinfo{person}{Aakanksha
  Chowdhery}, \bibinfo{person}{Srikanth Kandula}, {and}
  \bibinfo{person}{Surajit Chaudhuri}.} \bibinfo{year}{2018}\natexlab{}.
\newblock \showarticletitle{Accelerating Machine Learning Inference with
  Probabilistic Predicates}. In \bibinfo{booktitle}{\emph{Proceedings of the
  2018 International Conference on Management of Data (SIGMOD)}}.
  \bibinfo{pages}{1493--1508}.
\newblock
\href{https://doi.org/10.1145/3183713.3183751}{doi:\nolinkurl{10.1145/3183713.3183751}}


\bibitem[Mai et~al\mbox{.}(2026)]%
        {mai2026decidb}
\bibfield{author}{\bibinfo{person}{Anh~L. Mai}, \bibinfo{person}{Filip
  Milisov}, \bibinfo{person}{Hatim Rehmanjee}, \bibinfo{person}{Azza Abouzied},
  \bibinfo{person}{Peter~J. Haas}, {and} \bibinfo{person}{Alexandra Meliou}.}
  \bibinfo{year}{2026}\natexlab{}.
\newblock \bibinfo{title}{{DeciDB}: In-Database Processing of Decision
  Queries}.
\newblock
\urldef\tempurl%
\url{https://decidb.com}
\showURL{%
\tempurl}
\newblock
\shownote{Submitted to CIDR 2027}.


\bibitem[Marcus et~al\mbox{.}(2011)]%
        {marcus2011qurk}
\bibfield{author}{\bibinfo{person}{Adam Marcus}, \bibinfo{person}{Eugene Wu},
  \bibinfo{person}{David Karger}, \bibinfo{person}{Samuel Madden}, {and}
  \bibinfo{person}{Robert Miller}.} \bibinfo{year}{2011}\natexlab{}.
\newblock \showarticletitle{Human-powered Sorts and Joins}.
\newblock \bibinfo{journal}{\emph{Proceedings of the VLDB Endowment}}
  \bibinfo{volume}{5}, \bibinfo{number}{1} (\bibinfo{year}{2011}),
  \bibinfo{pages}{13--24}.
\newblock
\href{https://doi.org/10.14778/2047485.2047487}{doi:\nolinkurl{10.14778/2047485.2047487}}


\bibitem[Niculescu-Mizil and Caruana(2005)]%
        {niculescu2005predicting}
\bibfield{author}{\bibinfo{person}{Alexandru Niculescu-Mizil} {and}
  \bibinfo{person}{Rich Caruana}.} \bibinfo{year}{2005}\natexlab{}.
\newblock \showarticletitle{Predicting Good Probabilities with Supervised
  Learning}. In \bibinfo{booktitle}{\emph{Proceedings of the 22nd International
  Conference on Machine Learning (ICML)}}. \bibinfo{pages}{625--632}.
\newblock
\href{https://doi.org/10.1145/1102351.1102430}{doi:\nolinkurl{10.1145/1102351.1102430}}


\bibitem[Olteanu et~al\mbox{.}(2009)]%
        {olteanu2009sprout}
\bibfield{author}{\bibinfo{person}{Dan Olteanu}, \bibinfo{person}{Jiewen
  Huang}, {and} \bibinfo{person}{Christoph Koch}.}
  \bibinfo{year}{2009}\natexlab{}.
\newblock \showarticletitle{{SPROUT}: Lazy vs. Eager Query Plans for
  Tuple-Independent Probabilistic Databases}. In
  \bibinfo{booktitle}{\emph{Proceedings of the 25th International Conference on
  Data Engineering ({ICDE})}}. \bibinfo{pages}{640--651}.
\newblock


\bibitem[Parameswaran et~al\mbox{.}(2012)]%
        {parameswaran2012crowdscreen}
\bibfield{author}{\bibinfo{person}{Aditya~G. Parameswaran},
  \bibinfo{person}{Hector Garcia-Molina}, \bibinfo{person}{Hyunjung Park},
  \bibinfo{person}{Neoklis Polyzotis}, \bibinfo{person}{Aditya Ramesh}, {and}
  \bibinfo{person}{Jennifer Widom}.} \bibinfo{year}{2012}\natexlab{}.
\newblock \showarticletitle{{CrowdScreen}: Algorithms for Filtering Data with
  Humans}. In \bibinfo{booktitle}{\emph{Proceedings of the 2012 ACM SIGMOD
  International Conference on Management of Data}}. \bibinfo{pages}{361--372}.
\newblock
\href{https://doi.org/10.1145/2213836.2213878}{doi:\nolinkurl{10.1145/2213836.2213878}}


\bibitem[Patel et~al\mbox{.}(2025)]%
        {patel2024lotus}
\bibfield{author}{\bibinfo{person}{Liana Patel}, \bibinfo{person}{Siddharth
  Jha}, \bibinfo{person}{Melissa Pan}, \bibinfo{person}{Harshit Gupta},
  \bibinfo{person}{Parth Asawa}, \bibinfo{person}{Carlos Guestrin}, {and}
  \bibinfo{person}{Matei Zaharia}.} \bibinfo{year}{2025}\natexlab{}.
\newblock \showarticletitle{Semantic Operators and Their Optimization: Enabling
  {LLM}-Based Data Processing with Accuracy Guarantees in {LOTUS}}.
\newblock \bibinfo{journal}{\emph{Proceedings of the VLDB Endowment}}
  \bibinfo{volume}{18}, \bibinfo{number}{11} (\bibinfo{year}{2025}),
  \bibinfo{pages}{4171--4184}.
\newblock
\href{https://doi.org/10.14778/3749646.3749685}{doi:\nolinkurl{10.14778/3749646.3749685}}


\bibitem[{Perplexity AI}(2026a)]%
        {perplexity2026deciderflash}
\bibfield{author}{\bibinfo{person}{{Perplexity AI}}.}
  \bibinfo{year}{2026}\natexlab{a}.
\newblock \bibinfo{title}{{pplx-decider-flash-v1.2} Model Card}.
\newblock \bibinfo{howpublished}{Hugging Face}.
\newblock
\newblock
\shownote{\url{https://huggingface.co/perplexity-ai/pplx-decider-flash-v1.2}.
  Accessed 8 November 2026}.


\bibitem[{Perplexity AI}(2026b)]%
        {perplexity2026decider}
\bibfield{author}{\bibinfo{person}{{Perplexity AI}}.}
  \bibinfo{year}{2026}\natexlab{b}.
\newblock \bibinfo{title}{{pplx-decider-v1.2} Model Card}.
\newblock \bibinfo{howpublished}{Hugging Face}.
\newblock
\newblock
\shownote{\url{https://huggingface.co/perplexity-ai/pplx-decider-v1.2}.
  Accessed 8 November 2026}.


\bibitem[Platt(1999)]%
        {platt1999probabilistic}
\bibfield{author}{\bibinfo{person}{John~C. Platt}.}
  \bibinfo{year}{1999}\natexlab{}.
\newblock \showarticletitle{Probabilistic Outputs for Support Vector Machines
  and Comparisons to Regularized Likelihood Methods}.
\newblock In \bibinfo{booktitle}{\emph{Advances in Large Margin Classifiers}},
  \bibfield{editor}{\bibinfo{person}{Alexander~J. Smola},
  \bibinfo{person}{Peter Bartlett}, \bibinfo{person}{Bernhard Sch{\"o}lkopf},
  {and} \bibinfo{person}{Dale Schuurmans}} (Eds.). \bibinfo{publisher}{MIT
  Press}, \bibinfo{pages}{61--74}.
\newblock


\bibitem[Raasveldt and M{\"u}hleisen(2019)]%
        {raasveldt2019duckdb}
\bibfield{author}{\bibinfo{person}{Mark Raasveldt} {and}
  \bibinfo{person}{Hannes M{\"u}hleisen}.} \bibinfo{year}{2019}\natexlab{}.
\newblock \showarticletitle{{DuckDB}: an Embeddable Analytical Database}. In
  \bibinfo{booktitle}{\emph{Proceedings of the 2019 International Conference on
  Management of Data ({SIGMOD})}}. \bibinfo{pages}{1981--1984}.
\newblock
\href{https://doi.org/10.1145/3299869.3320212}{doi:\nolinkurl{10.1145/3299869.3320212}}


\bibitem[Russo et~al\mbox{.}(2026)]%
        {russo2026abacus}
\bibfield{author}{\bibinfo{person}{Matthew Russo}, \bibinfo{person}{Chunwei
  Liu}, \bibinfo{person}{Sivaprasad Sudhir}, \bibinfo{person}{Gerardo
  Vitagliano}, \bibinfo{person}{Michael Cafarella}, \bibinfo{person}{Tim
  Kraska}, {and} \bibinfo{person}{Samuel Madden}.}
  \bibinfo{year}{2026}\natexlab{}.
\newblock \showarticletitle{{Abacus}: A Cost-Based Optimizer for Semantic
  Operator Systems}.
\newblock \bibinfo{journal}{\emph{Proceedings of the VLDB Endowment}}
  \bibinfo{volume}{19}, \bibinfo{number}{5} (\bibinfo{year}{2026}),
  \bibinfo{pages}{1060--1073}.
\newblock
\href{https://doi.org/10.14778/3796195.3796215}{doi:\nolinkurl{10.14778/3796195.3796215}}


\bibitem[Saadeh and Senellart(2026)]%
        {saadeh2026preserving}
\bibfield{author}{\bibinfo{person}{Angelo Saadeh} {and} \bibinfo{person}{Pierre
  Senellart}.} \bibinfo{year}{2026}\natexlab{}.
\newblock \showarticletitle{Preserving {LLM} Output Distributions for
  Probabilistic Query Evaluation}. In \bibinfo{booktitle}{\emph{Proceedings of
  the 35th ACM International Conference on Information and Knowledge Management
  (CIKM)}}. \bibinfo{pages}{9245--9249}.
\newblock
\href{https://doi.org/10.1145/3799682.3840264}{doi:\nolinkurl{10.1145/3799682.3840264}}


\bibitem[Sen et~al\mbox{.}(2010)]%
        {sen2010readonce}
\bibfield{author}{\bibinfo{person}{Prithviraj Sen}, \bibinfo{person}{Amol
  Deshpande}, {and} \bibinfo{person}{Lise Getoor}.}
  \bibinfo{year}{2010}\natexlab{}.
\newblock \showarticletitle{Read-Once Functions and Query Evaluation in
  Probabilistic Databases}.
\newblock \bibinfo{journal}{\emph{Proceedings of the VLDB Endowment}}
  \bibinfo{volume}{3}, \bibinfo{number}{1} (\bibinfo{year}{2010}),
  \bibinfo{pages}{1068--1079}.
\newblock


\bibitem[Senellart et~al\mbox{.}(2018)]%
        {senellart2018provsql}
\bibfield{author}{\bibinfo{person}{Pierre Senellart}, \bibinfo{person}{Louis
  Jachiet}, \bibinfo{person}{Silviu Maniu}, {and} \bibinfo{person}{Yann
  Ramusat}.} \bibinfo{year}{2018}\natexlab{}.
\newblock \showarticletitle{{ProvSQL}: Provenance and Probability Management in
  {PostgreSQL}}.
\newblock \bibinfo{journal}{\emph{Proceedings of the VLDB Endowment}}
  \bibinfo{volume}{11}, \bibinfo{number}{12} (\bibinfo{year}{2018}),
  \bibinfo{pages}{2034--2037}.
\newblock
\href{https://doi.org/10.14778/3229863.3236253}{doi:\nolinkurl{10.14778/3229863.3236253}}


\bibitem[Settles(2009)]%
        {settles2009active}
\bibfield{author}{\bibinfo{person}{Burr Settles}.}
  \bibinfo{year}{2009}\natexlab{}.
\newblock \bibinfo{booktitle}{\emph{Active Learning Literature Survey}}.
\newblock \bibinfo{type}{Computer Sciences Technical Report} 1648.
  \bibinfo{institution}{University of Wisconsin--Madison}.
\newblock


\bibitem[Shankar et~al\mbox{.}(2025)]%
        {shankar2025docetl}
\bibfield{author}{\bibinfo{person}{Shreya Shankar}, \bibinfo{person}{Tristan
  Chambers}, \bibinfo{person}{Tarak Shah}, \bibinfo{person}{Aditya~G.
  Parameswaran}, {and} \bibinfo{person}{Eugene Wu}.}
  \bibinfo{year}{2025}\natexlab{}.
\newblock \showarticletitle{{DocETL}: Agentic Query Rewriting and Evaluation
  for Complex Document Processing}.
\newblock \bibinfo{journal}{\emph{Proceedings of the VLDB Endowment}}
  \bibinfo{volume}{18}, \bibinfo{number}{9} (\bibinfo{year}{2025}),
  \bibinfo{pages}{3035--3048}.
\newblock
\href{https://doi.org/10.14778/3746405.3746426}{doi:\nolinkurl{10.14778/3746405.3746426}}


\bibitem[Shin et~al\mbox{.}(2015)]%
        {shin2015deepdive}
\bibfield{author}{\bibinfo{person}{Jaeho Shin}, \bibinfo{person}{Sen Wu},
  \bibinfo{person}{Feiran Wang}, \bibinfo{person}{Christopher~De Sa},
  \bibinfo{person}{Ce Zhang}, {and} \bibinfo{person}{Christopher R{\'{e}}}.}
  \bibinfo{year}{2015}\natexlab{}.
\newblock \showarticletitle{Incremental Knowledge Base Construction Using
  {DeepDive}}.
\newblock \bibinfo{journal}{\emph{Proceedings of the VLDB Endowment}}
  \bibinfo{volume}{8}, \bibinfo{number}{11} (\bibinfo{year}{2015}),
  \bibinfo{pages}{1310--1321}.
\newblock


\bibitem[Suciu et~al\mbox{.}(2011)]%
        {suciu2011pdb}
\bibfield{author}{\bibinfo{person}{Dan Suciu}, \bibinfo{person}{Dan Olteanu},
  \bibinfo{person}{Christopher R{\'e}}, {and} \bibinfo{person}{Christoph
  Koch}.} \bibinfo{year}{2011}\natexlab{}.
\newblock \bibinfo{booktitle}{\emph{Probabilistic Databases}}.
\newblock \bibinfo{publisher}{Morgan \& Claypool}.
\newblock
\href{https://doi.org/10.2200/S00362ED1V01Y201105DTM016}{doi:\nolinkurl{10.2200/S00362ED1V01Y201105DTM016}}


\bibitem[{TypeSafe AI}(2026)]%
        {typesafe2026jev}
\bibfield{author}{\bibinfo{person}{{TypeSafe AI}}.}
  \bibinfo{year}{2026}\natexlab{}.
\newblock \bibinfo{title}{Introducing System One Models \& {Jev}}.
\newblock \bibinfo{howpublished}{TypeSafe AI Blog, 15 September 2026}.
\newblock
\newblock
\shownote{\url{https://typesafe.ai/blog/introducing-system-one-models-and-jev}.
  Accessed 8 November 2026}.


\bibitem[Wang et~al\mbox{.}(2026)]%
        {wang2026jevdb}
\bibfield{author}{\bibinfo{person}{Zhengle Wang}, \bibinfo{person}{Hanxu Yan},
  \bibinfo{person}{Fuheng Zhao}, {and} \bibinfo{person}{Chunwei Liu}.}
  \bibinfo{year}{2026}\natexlab{}.
\newblock \bibinfo{title}{Prune First, Decide Fast: Scalable Semantic Query
  Processing with {JEVDB}}.
\newblock
\showeprint[arxiv]{2610.02046}
\urldef\tempurl%
\url{https://arxiv.org/abs/2610.02046}
\showURL{%
\tempurl}


\bibitem[Widom(2005)]%
        {widom2005trio}
\bibfield{author}{\bibinfo{person}{Jennifer Widom}.}
  \bibinfo{year}{2005}\natexlab{}.
\newblock \showarticletitle{Trio: A System for Integrated Management of Data,
  Accuracy, and Lineage}. In \bibinfo{booktitle}{\emph{Proceedings of the
  Second Biennial Conference on Innovative Data Systems Research (CIDR)}}.
\newblock
\urldef\tempurl%
\url{https://www.cidrdb.org/cidr2005/papers/P22.pdf}
\showURL{%
\tempurl}


\bibitem[Zeighami et~al\mbox{.}(2025)]%
        {zeighami2025bargain}
\bibfield{author}{\bibinfo{person}{Sepanta Zeighami}, \bibinfo{person}{Shreya
  Shankar}, {and} \bibinfo{person}{Aditya Parameswaran}.}
  \bibinfo{year}{2025}\natexlab{}.
\newblock \showarticletitle{Cut Costs, Not Accuracy: {LLM}-Powered Data
  Processing with Guarantees}.
\newblock \bibinfo{journal}{\emph{Proceedings of the ACM on Management of
  Data}} \bibinfo{volume}{3}, \bibinfo{number}{6} (\bibinfo{year}{2025}),
  \bibinfo{pages}{1--26}.
\newblock
\href{https://doi.org/10.1145/3769776}{doi:\nolinkurl{10.1145/3769776}}


\end{thebibliography}

\end{document}